# Electrodynamics of magnetostatic waves in the YIG layer and in 1D magnonic crystals

M.V. Davidovich

Saratov National Research State University named after N.G. Chernyshevsky, Saratov, Russia

davidovichmv@info.sgu.ru

An electrodynamic method for crosslinking (matching) waves and obtaining dispersion characteristics in an arbitrary direction of an external magnetic field for a shielded and free ferrite layer, as well as for a 1D magnon crystal, is considered. Layer transfer matrices, dispersion equations, electrodynamic calculations of dispersion and losses with allowance for dissipation and their comparison with the magnetostatic approximation are presented, and the regions of forward and backward complex waves are determined. The possibilities of the transition of slow waves to fast waves and forward waves to reverse waves are shown. The obtained transmission matrices are used to analyze waves in a magnon crystal.

## 1. INTRODUCTION

Non-exchangeable strongly retarded magnetostatic dipole waves (MSWs) have been studied for a long time on the basis of the approximate quasi-static Walker equation (WE) for the magnetic potential using the partial domain method [1-7]. In addition to the stitching method, a variation method based on WE was also used [8]. There have also been works of rigorous electrodynamic analysis using the magnetic permeability tensor (MPT) of ferrite iron-yttrium garnet (YIG) films, for example, [7-10]. In [7,8], the Maxwell equations (MEs), which splits into E-waves and H-waves, was investigated. In [9], the most complete dispersion equation (DE) for tangential magnetization was investigated. According to MEs, plasmons and magnetoplasmons exist in the entire frequency range, and their dispersion branches are continuous in the complex domain. We will take into account the dissipation in the final results, but in the intermediate results, for convenience and when determining the boundaries of the frequency regions, we will often consider it absent. Then, with the exclusion of dissipation in some frequency regions (forbidden zones), the real parts of the propagation constants become imaginary. Dissipation makes all branches complex and continuous. In forbidden regions, waves become fast and leakage, losses can be large even with a small attenuation parameter. Waves with dissipation are considered in [10] in the electrodynamic approach, although losses in MSW are usually not considered. The approach in [5-10] is also based on the method of stitching (matching) of fields in subdomains and is suitable for plane-layered configurations. Loss accounting is very important, especially in areas of small and extremely large decelerations. Waves with small decelerations will also be called MSW, although it is more correct to call them magnetic polaritons. Recently, in addition to the magnetostatic approximation (MSA), rigorous electrodynamic approaches based on numerical methods for solving Maxwell's equations with specified dielectric and magnetic permittivity of regions have been used to analyze non-exchangeable MSW, for example, the finite element method using commercial software packages, as well as methods for solving the nonlinear Landau-Lifshitz equation [11,12]. However, the mode-matching method has not lost its relevance. Unlike commercial software packages, it allows you to explicitly find fields in the form of formulas, which in some cases is important, and not only to get pictures of the distribution of fields. His results can be used, for example, for plane-layered structures with inhomogeneous layers, for dimensionality reduction in the method of integral equations, for magnetoplasmons in 1D and 2D structures [13,14] and magnonic crystals (MCs) [15-23]. Rigorous solutions of problems for both MCs and MSWs are possible on the basis of the method of volumetric integral equations [24]. It allows us to consider inhomogeneous structures with arbitrary boundaries, including inhomogeneous magnetic fields and demagnetization fields, but requires approximation of six field components in the general case, which leads to a large problem dimension. It is possible to reduce the dimension of the problem in the VIE method based on the stitching method, expressing some of the components of the fields through others. In this case, the minimum number of independent components is two. Therefore, it is advisable to consider stitching methods from this point of view.

*The aim of the work is* to obtain general expressions for the transfer matrices of ferrite and dielectric layers under arbitrary magnetization and wave propagation, and dispersion equations for the layer and for a 1D magnon crystal taking into account dissipation. The aim is also to study forward and reverse waves in the simplest ferrite layer type structure. There are three definitions of the backward waves [25,26]: based on the dispersion and the sign of the group velocity, based on the direction of the Poynting vector and the speed of energy movement, and on the ratio of the real and imaginary parts of the wave vector. The first definition is usually used [6, 7]. However, a strictly group velocity cannot be used in conditions of dissipation. Calculating the Poynting vector is a rather laborious task that generally requires determining the milestones of the field components. We use the third and simplest approach based on the ratio of the real and imaginary parts of the wave vector. In this case, with both types of dispersion (normal and abnormal), forward and reverse waves are possible. The article is organized as follows. In section 2, the dispersion equations for the problem of an electromagnetic wave in a ferrite layer are considered. The problem statement, the mode-matching method, forward and backward waves, and numerical results are considered. The electrodynamic approach is compared with the MSA. In section 3, the DE for a 1D magnon crystal is considered and solved. Homogenization, the possibility of obtaining hyperbolic dispersion and an effective magnetic permeability close to zero are considered. A number of numerical results are presented in section 4. Some cumbersome ratios are included in the Application.

## 2. FERRITE LAYER IN A MAGNETIC FIELD

### 2.1. Statement of the problem

The object of the study is a JIG film of thickness $t$. We believe that the film is homogeneous and is described by the MPT and scalar dielectric permittivity (DP). The MPT tensor $\hat{\mu}(\omega, \mathbf{H}_0)$ depends on the external magnetic field $\mathbf{H}_0$. In the case of the direction of the field along the $z$ axis, we have a linearized MPT

$$\hat{\mu}(\omega, \mathbf{z}_0 H_0) = \begin{bmatrix} \mu_{xx} & -i\beta & 0 \\ i\beta & \mu_{yy} & 0 \\ 0 & 0 & \mu_{zz} \end{bmatrix}, \tag{2.1}$$

where $\mu = \mu_{\perp} = \mu_{xx} = \mu_{yy} = 1 + \kappa^{\mu}$, $\mu_{zz} = 1$, at the same time [3,28–30]: $\kappa^{\mu} = (\tilde{\omega}_{0L} + i\alpha\omega)\omega_M / \left[(\tilde{\omega}_{0L} + i\alpha\omega)^2 - \omega^2\right]$, $\beta = -\omega\omega_M \left[(\tilde{\omega}_{0L} + i\alpha\omega)^2 - \omega^2\right]$, $\omega_r = 2\alpha\omega_H$, $\mu_{\tau}^2 = \mu^2 - \beta^2$. For rarefied media $\tilde{\omega}_{0L} = \omega_{0L}$, $\omega_{0L} = \mu_0 e H_{0z} / m_e$ is the Larmor frequency of spin precession in an external magnetic field, $\omega_M = \mu_0 \gamma_e M_0$ is the frequency associated with saturation magnetization $M_0 = N_m \mu_d$, where $N_m$ is the number of magnetic dipole moments μd per unit volume, $\omega_r$ is the relaxation frequency associated with the width of the ferromagnetic resonance line and determining dissipation, $\gamma_e = ge/(2m_e)$ is the gyromagnetic (more precisely, magnetomechanical or magnetogyric) ratio (in our case $\gamma_e = e/m_e$), the time dependence is taken as $\exp(i\omega t)$. We introduce a value $\eta$ that determines the magnetization energy $w(\mathbf{M}) = -\mu_0 \eta (\mathbf{z}_0 \mathbf{M})/2$. The Larmor precession frequency $\omega_{0L} = eB_0/m_e$ can be varied widely. For Tl, it is equal to 176 GHz, therefore, for weak fields it lies in the microwave range. We will also denote it $\omega_H = \omega_{0L} = e\mu_0 H_{iz}/m_e$, meaning the inner field $H_{iz}$. For a high-quality YIG film $\alpha = 10^{-4}$, therefore we take $\kappa^{\mu} \approx \omega_H \omega_M / \left[\omega_H^2 - \omega^2 + i\omega_r \omega\right]$, $\beta = -\kappa^{\mu} \omega / \omega_H$.

Note that $\mu_\tau^2 = 0$ at $\omega = \omega_H + \omega_M$ and the same time $\mu = \beta$, $\kappa^\mu = -1/\left[2 + \omega_M/\omega_H\right]$, $\beta = -\kappa^\mu \left(1 + \omega_M/\omega_H\right)$. The frequency $\omega_M$ for high-quality films can reach tens of GHz. In reality, spins in a ferromagnetics are affected not by external induction $B_{0z} = \mu_0 H_{0z}$, but by induction associated with an internal field $H_{iz} = H_{0z} + \eta M_0 - N_{zz} M_0$ [28]. Therefore, in (1) we should take $\tilde{\omega}_{0L} = \gamma_e \mu_0 M_0 \left(\eta + H_{0z}/M_0 - N_{zz}\right)$, $\omega_r = \tilde{\omega}_{0L} \varsigma/\omega_M$, where $N_{zz}$ is the component of the tensor of demagnetizing coefficients, $\eta$ is the anisotropy constant. For thin films with tangential magnetization $\tilde{\omega}_{0L} \approx \omega_{0L}$. The attenuation is determined by the value $\varsigma = \tau_1^{-1} + \tau_2^{-1}$, where $\tau_{1,2}$ are the relaxation times when taking into account the two relaxation terms $\tau_1^{-1} \mathbf{H}_i$ and $-\tau_2^{-1} \mathbf{M}_0 \times \mathbf{M}_0 \times \mathbf{H}_i / M_0^2$ in the Landau-Lifshitz-Hilbert equation. Usually, one term in the Hilbert form is taken into account. Neglecting the dissipation gives $\mu_{xx} = \mu_{yy} < 0$ in the band $\omega_H < \omega < \sqrt{\left(\omega_M + \omega_H\right)\omega_H} = \omega_0$. Microwave frequencies usually correspond to this condition. The MPT matrix is antisymmetric and Hermitian without dissipation. In case of losses, hermiticity is disrupted. If a conductive layer is used instead of a dielectric layer, the dielectric permittivity (DP) in the Drude-Lorentz form $\varepsilon = \varepsilon_L - \omega_p^2/\left(\omega^2 - i\omega\omega_{co}\right)$ should be taken into account, in which the losses are determined by the collision frequency $\omega_{co}$, and the plasma frequency $\omega_p$ is determined by the carrier concentration. The absence of free charges ($\omega_p = 0$) leads to dielectric properties determined only by the Lorentz term $\varepsilon_L$. In a magnetic field $\mathbf{H} = \mathbf{z}_0 H_0$, DP becomes a tensor with components: $\varepsilon_{zz} = \varepsilon = \varepsilon_L - \omega_p^2/\left(\omega^2 - i\omega\omega_{co}\right)$, $\varepsilon_{xx} = \varepsilon_{xx} = \varepsilon_\perp = \varepsilon_L - \omega_p^2/\left(\omega^2 - \omega_H^2 - i\omega\omega_{co}\right)$, $\varepsilon_{xy} = -\varepsilon_{yx} = -i\alpha = \omega_p^2 \omega_H/\left(\omega^3 - \omega\omega_H^2 - i\omega^2\omega_{co}\right)$, and the remaining components of the tensor are zeros. Here $\omega_{co}$ is the frequency of collisions. Therefore, solving the YIG film problem automatically provides a solution for a magnetized conductive film by replacing $\mu \to \varepsilon_\perp$, $\beta \to \alpha$, $\mu_{zz} \to \varepsilon_{zz}$. It should be noted that for metallic films, plasma frequencies $\omega_p$ lie in the UV range, and for ferrite films, frequencies $\omega_M$ usually lie in the microwave range. Using semiconductor films, changing their temperature and alloying, it is possible to vary $\omega_p$ and $\omega_{co}$ over a wide range, up to the THz and microwave ranges [31].

## 2.2. Mode-matching method for YIG film

Let us first consider the structure in the form of a ferrite layer of thickness t along the $x$ axis with magnetic permeability (1) and the case of wave motion along the $z$ axis. Then we further consider the case of motion at an angle and motion along the $x$ and $y$ axes. We will use a normalized alternating magnetic field $\mathbf{h} = Z_0\mathbf{H}$ and a normalized complex wave vector $\boldsymbol{\kappa} = \mathbf{k}/k_0$ (deceleration). Here $Z_0 = \sqrt{\mu_0/\varepsilon_0} = 120\pi$ Ohms. We are looking for solutions in the ferrite layer in the form of a wave with a dependence $\exp(i\omega t - i\mathbf{kr})$ for Maxwell's equations (MEs) $\nabla \times \mathbf{h} = ik_0\varepsilon\mathbf{E}$, $\nabla \times \mathbf{E} = -ik_0\hat{\mu}\mathbf{h}$ with a linearized MPT $\hat{\mu}$. The general linearized UM for film have the form [30]: $(\partial_y h_z - \partial_z h_y)/\varepsilon = ik_0E_x$, $(\partial_z h_x - \partial_x h_z)/\varepsilon = ik_0E_y$, $(\partial_x h_y - \partial_y h_x)/\varepsilon = ik_0E_z$, $\partial_y E_z - \partial_z E_y = -ik_0(\mu h_x - i\beta h_y)$, $\partial_z E_x - \partial_x E_z = -ik_0(\mu h_y + i\beta h_x)$, $\partial_x E_y - \partial_y E_x = -ik_0h_z$. If the film is homogeneous along $z$ and $y$ and inhomogeneous along $x$, then substitutions $\partial_z = -ik_z$, $\partial_y = -ik_y$ can be made, and waves with dependence $\exp(-ik_z z - ik_y y)$ are possible. Since the x-axis acts as the coordinate along which the heterogeneity of the structure takes place, it is advisable to consider it as the axis of wave propagation and classify the waves relative to it. The problem can be solved in two ways. The first is to express all the transverse components ($y$,$z$) in terms of the longitudinal ones (along x). The second is to exclude the longitudinal components, having obtained the connection of the transverse components with their derivatives $\partial_x$. Let's first consider the second method. By making substitutions, we bring the equations to the form represented by formulas (A1) of the Appendix. We have substituted the last two equations in them into the first four, which determine the relationship of the tangent components $E_y$, $h_z$, $E_z$, $H_y$ by means of a 4x4 matrix. We denote this 4-matrix $\overleftrightarrow{A}_\mu(x)$. It connects 4-vectors $u(x) = (E_y(x), h_y(x), E_z(x0), h_z(x))$ at points $x=0$ and $x=t$. Indeed, the solution of these differential equations in the case of an $x$-homogeneous film has the form $u(x) = \exp\left(k_0\overleftrightarrow{A}^{\mu x}x\right)u(0)$,

$$
\overleftrightarrow{A}^{\mu x} = \begin{bmatrix}
0 & -i\left(1-\kappa_y^2/\varepsilon\right) & 0 & -i\kappa_y\kappa_z/\varepsilon \\
-i\left(\varepsilon-\kappa_z^2/\mu\right) & 0 & -i\kappa_z\kappa_y/\mu & \kappa_z\beta/\mu \\
\kappa_z\beta/\mu & -i\kappa_z\kappa_y/\varepsilon & -\beta\kappa_y/\mu & i\left(\mu_\tau^2\varepsilon+\mu\kappa_z^2\right)/(\varepsilon\mu) \\
i\kappa_y\kappa_z/\mu & 0 & i\left(\varepsilon-\kappa_y^2/\mu\right) & \kappa_y\beta/\mu
\end{bmatrix}. \tag{2.2}
$$

The matrix is also easy to obtain for arbitrary tensors DP and MPT. Accordingly, the case of an arbitrary orientation of the magnetic field is realized. The transmission matrix takes the form $\hat{T}^\mu(t) = \exp(A^{\mu x}k_0t)$. The above differential equations are also solved for an inhomogeneous film. Substituting Maxwell's equation $\mathbf{E} = \nabla \times \mathbf{h} / (ik_0\varepsilon)$ into another equation, we get $\nabla \times \nabla \times \mathbf{h} - k_0^2 \varepsilon \hat{\mu} \mathbf{h} = 0$. The operator's $\nabla \times \nabla \times$ action can be represented as a matrix (A2) [32]. The Fresnel equation (FE) takes the form

$$\det \begin{bmatrix} \kappa_y^2 + \kappa_z^2 - \varepsilon\mu & -\kappa_x \kappa_y + i\varepsilon\beta & -\kappa_x \kappa_z \\ -\kappa_y \kappa_x - i\varepsilon\beta & \kappa_x^2 + \kappa_z^2 - \varepsilon\mu & -\kappa_y \kappa_z \\ -\kappa_z \kappa_x & -\kappa_z \kappa_y & \kappa_x^2 + \kappa_y^2 - \varepsilon \end{bmatrix} = 0 . \tag{2.3}$$

It describes waves in an infinite pattern. For an *x*-finite film, the fields in it and in vacuum should be “stitched” (matched). At $x<0$, the fields can be represented as a set of E-waves and H-waves (relative to the *x*–axis) with wave resistances $\rho_e = \sqrt{k_0^2 - k_y^2 - k_z^2} / k_0$, $\rho_h = k_0 / \sqrt{k_0^2 - k_y^2 - k_z^2}$, moving away from the film in the -x direction (formulas (A3)). For $x>\mathrm{t}$, the fields can be represented as a set of E-waves and H-waves moving away from the film in the *x* direction (formulas (A4)). Using the transmission matrix, we obtain the equations

$$\begin{gathered} E_y(0) = E_{0y} = \left(T_{11}^{\mu} + T_{12}^{\mu} \rho_e^{-1}\right) E_{ty} + \left(T_{13}^{\mu} - T_{14}^{\mu} \rho_h^{-1}\right) E_{tz} , \\ h_z(0) = -E_{0y} \rho_e^{-1} = \left(T_{21}^{\mu} + T_{22}^{\mu} E_{ty} \rho_e^{-1}\right) E_{ty} + \left(T_{23}^{\mu} - T_{24}^{\mu} E_{tz} \rho_h^{-1}\right) E_{tz} , \\ E_z(0) = E_{0z} = \left(T_{31}^{\mu} + T_{32}^{\mu} E_{ty} \rho_e^{-1}\right) E_{ty} + \left(T_{33}^{\mu} - T_{34}^{\mu} E_{tz} \rho_h^{-1}\right) E_{tz} , \\ h_y(0) = E_{0z} \rho_h^{-1} = \left(T_{41}^{\mu} + T_{42}^{\mu} E_{ty} \rho_e^{-1}\right) E_{ty} + \left(T_{43}^{\mu} - T_{44}^{\mu} E_{tz} \rho_h^{-1}\right) E_{tz} . \end{gathered} \tag{2.4}$$

From this system of equation we find DE (see (A5)–(A8)):

$$\begin{gathered} \frac{1}{\rho_h^{-1}} = \sqrt{1 - \kappa_y^2 - \kappa_z^2} = D(k_y, k_z) = \\ = \frac{\left(T_{31}^{\mu} + T_{32}^{\mu} \rho_e^{-1}\right) a(k_y, k_z) - \left(T_{33}^{\mu} - T_{34}^{\mu} \rho_h^{-1}\right) b(k_y, k_z)}{\left(T_{41}^{\mu} + T_{42}^{\mu} \rho_e^{-1}\right) a(k_y, k_z) - \left(T_{43}^{\mu} - T_{44}^{\mu} \rho_h^{-1}\right) b(k_y, k_z)} \end{gathered} . \tag{2.5}$$

Here $a(k_y, k_z) = T_{23}^{\mu} - T_{24}^{\mu} \rho_h^{-1} + \rho_e^{-1} T_{13}^{\mu} - \rho_e^{-1} \rho_h^{-1} T_{14}^{\mu}$, $b(k_y, k_z) = \rho_e^{-1} T_{11}^{\mu} + \rho_e^{-2} T_{12}^{\mu} + T_{21}^{\mu} + T_{22}^{\mu} \rho_e^{-1}$, the determinant of the system has dropped out of formula (5). This is the DE connecting the propagation constants and the wavenumber. Let 's rewrite it as $\kappa_z = \pm \sqrt{1 - \kappa_y^2 - D^2(k_y, k_z)}$. The signs correspond to opposite waves. This value is obtained by squaring, so there may be additional roots. Obviously, DE (5) can be written in several equivalent forms, getting in the left part $\rho_{e,h}^{\pm 1}$, or even $\rho_{e,h}^{\pm 2}$. This allows you to change the type of the iterative formula, which often changes the convergence, since the simple iteration method for DE can converge only to a specific solution from a set of solutions. If metal screens with infinitely high conductivity are located on both sides of the film at a distance *d*, then this is also true when replacing wave resistances: $\rho_{e,h} = i\rho_{e,h} \tan\left(\sqrt{k_0^2 - k_y^2 - k_z^2}\, d\right)$. Then, at $d$=0 (shielding), the impedances become infinitesimally small, and the control unit should be taken as $D(k_y, k_z) = \left(T_{34}^{\mu} T_{12}^{\mu} - T_{32}^{\mu} T_{14}^{\mu}\right) / \left(T_{44}^{\mu} T_{12}^{\mu} - T_{42}^{\mu} T_{14}^{\mu}\right)$. According to FE, it has two values for each frequency and a $k_y$ value. Accordingly, we have four dispersion branches for DE. Also, according to UV, it has two meanings of $\kappa_y^2$. It is impossible to assume that $\kappa_y$ in (5) is real. You can only put $\kappa_y = 0$ (a wave along $z$). When the phase moves at an angle $\theta$ to the field, the wave number is complex $\mathbf{q} = \mathbf{n}'q' - i\mathbf{n}''q''$. Let us assume $\kappa_z = q\cos(\theta)$, $\kappa_y = q\sin(\theta)$, $q = q' - iq''$, $q^2 = |\mathbf{q}|^2 = |\kappa_y|^2 + |\kappa_z|^2$. The directions of the unit vectors $\mathbf{n}'$ and $\mathbf{n}''$, generally speaking, are different. Therefore, the given ratios are approximate: if for $\kappa_z' = q'\cos(\theta)$, then another angle should be used for losses $\kappa_z'' = q''\cos(\tilde{\theta})$, which is not known. Considering it to be the same and substituting these values into the DE, we obtain the equation with respect to : $q = q' - iq''$: $q = \pm\sqrt{1 - D(q\sin(\theta), q\cos(\theta))}$. Obviously, the angles coincide only in an isotropic medium. Next, we will get the exact DE for the motion of the wave at an angle. Each of the four branches (5) may have additional branches when $k_x$ changes in FE. To set the beginning of iterations, you need to set the initial value $k_z$. This can be done from FE or from WE for inverse volumetric MSWs. Assuming the value $\kappa_y = 0$, we get the initial value $k_{zn}$. The FE is written as $\kappa_z^4 - B\kappa_z^2 + C = 0$, $\kappa_{z\pm}^2 = B/2 \pm \sqrt{B^2/4 - C}$, where the determinant and coefficients are given in formulas (A9)– (A11). Assuming $k_y$=0, we obtain a simpler equation with coefficients $B = 2\varepsilon\mu - (\mu + 1)\kappa_x^2$, $C = \left(\mu\kappa_x^2 - \varepsilon\mu_\tau^2\right)\left(\kappa_x^2 - \varepsilon\right)$. Consider the possibility of a large slowdown while ignoring losses. For SMEs, $k_0$=0, and follows from WE we get $\mu\left(k_x^2 + k_y^2\right) + k_z^2 = 0$ . For a large deceleration, the value $\mu k_x^2$ must be negative and large in modulus, so a frequency range $\omega_H < \omega < \omega_0 = \sqrt{\omega_H(\omega_H + \omega_M)}$ is necessary. It is convenient to introduce characteristic frequencies that determine the range of positive and negative values $\mu$, $\beta$, $\mu_\tau^2$, $\mu_\tau^2/\mu$, ignoring dissipation. The $\mu$ varies from $1 + \omega_M/\omega_H$ to $\infty$ in the range $0 < \omega < \omega_H$, and $\beta$ varies from 0 to $-\infty$. The value $\mu_\tau^2$ changes from $(1 + \omega_M/\omega_H)^2$ to $\infty$, and at the frequency $\omega_H$ goes through infinity, becomes negative and increases from $-\infty$ to zero in the range $\omega_H < \omega < \omega_2 = \omega_H + \omega_M$, then becomes positive and then tends to unity. On the frequency $\omega_0$ we have $\mu_\tau^2 = -(1 + \omega_M/\omega_H)$. The $\mu$ in the $\omega_H < \omega < \omega_0$ is negative and varies from $-\infty$ to zero. In this range $\beta$ varies from $\infty$ to $\sqrt{1 + \omega_M/\omega_H}$ . Then $\mu$ increases to 1 at infinitely high frequencies, and $\beta$ decreases to zero. The value $\mu_\tau^2/\mu$ varies according to the numerator and denominator, i.e. it is positive in the range $(0, \omega_0)$, negative in the range $(\omega_0, \omega_2)$ and positive at $\omega > \omega_2$. It changes from $1+\omega_M/\omega_H$ at zero to $2+\omega_M/\omega_H$ at a frequency $\omega_H$, grows indefinitely at a frequency $\omega_0$, passes through it, becomes negative and grows to zero at a frequency $\omega_2$. Then it is positive and grows to one. Let's also denote the frequency $\omega_1 = \omega_H + \omega_M/2$ – the high-frequency cutoff of the surface MSW. In the simplest problem with metallization of the film boundary (considering the metal to be an ideal conductor) , at low $t$ we have a large value $k_{xn}^2 = (n\pi/t)^2$, so the DE for MSP has the form $k_z^2 = -\mu\left[(n\pi/t)^2 + \kappa_y^2\right]$. Neglecting the dissipation, we obtain

$$\omega = \sqrt{\omega_H^2 + \omega_H\omega_M \frac{(n\pi/t)^2 + k_y^2}{(n\pi/t)^2 + k_y^2 + k_z^2}}.$$

Accounting for dissipation is quite simple [3]: it is necessary to replace $\omega_H \rightarrow \omega_H + i\alpha\omega$, which gives

$$k_z = k_z' - ik_z'' = \frac{n\pi}{t}\sqrt{\frac{\omega_M\omega_H(1+i\alpha\omega/\omega_H)}{\omega^2 - \omega_H^2(1+i\alpha\omega/\omega_H)^2} - 1}. \tag{2.6}$$

This is where $\kappa_y=0$ is set. The DE for a free film in MSP has the form [3,7]

$$(\mu+1)k_z^2 + (\mu_\tau^2+1)k_y^2 + 2\mu\sqrt{(-k_z^2/\mu - k_y^2)(k_z^2+k_y^2)}\cot\left(t\sqrt{-k_z^2/\mu - k_y^2}\right) = 0.$$

When moving at an angle $\theta$, assuming $k_z = q\cos(\theta)$ and $k_y = q\sin(\theta)$, we have the DE

$$q = \frac{\arctan\left(\frac{-2\mu\sqrt{-\cos^2(\theta)/\mu - \sin^2(\theta)}}{(\mu+1)\cos^2(\theta) + (\mu_\tau^2+1)\sin^2(\theta)}\right) + n\pi}{t\sqrt{-\cos^2(\theta)/\mu - \sin^2(\theta)}}.$$

It is approximate and simplified when moving along the field

$$k_z = \frac{\sqrt{-\mu}}{t}\arctan\left(\frac{2\sqrt{-\mu}}{-\mu-1}\right) + \frac{n\pi\sqrt{-\mu}}{t}. \tag{2.7}$$

Near the frequency $\omega_H$, the MP is negative and large, and the deceleration $k_z = (n\pi\sqrt{-\mu})/t$ is also large and decreases with increasing frequency. It vanishes at a frequency $\omega_0$. At the frequency $\omega = \omega_H\sqrt{1+\omega_H\omega_M/2}$ according to (7), the arctangent and $k_z$ suffer a jump the smaller the greater the deceleration $n$, Fig. 1. From (6) and (7) for $k_z^2 \rightarrow \infty$ we have $\omega = \omega_H$. If $k_z^2 \rightarrow 0$ necessary $\omega = \sqrt{\omega_H^2 + \omega_H\omega_M}$. However, in the vicinity of this frequency, MSA is not applicable. A strict result should be obtained from DE (5) using FE. Figures 1 and 2 show the corresponding results for equations (6) and (7), taking into account losses. On them, the DE branch was chosen so that $\mathrm{Re}(k_z)>0$ (we will continue to make this choice). At the same time, in Fig. 2 the imaginary part $-k_z'' = \mathrm{Im}(k_z)$ is positive everywhere, which means negative losses, or reverse waves over the entire range (even if the dispersion below the frequency $\omega_H$ is positive). In the area of maximum deceleration (near the frequency $\omega_H$) the losses are also maximal and $k_z' \sim -k_z''$.

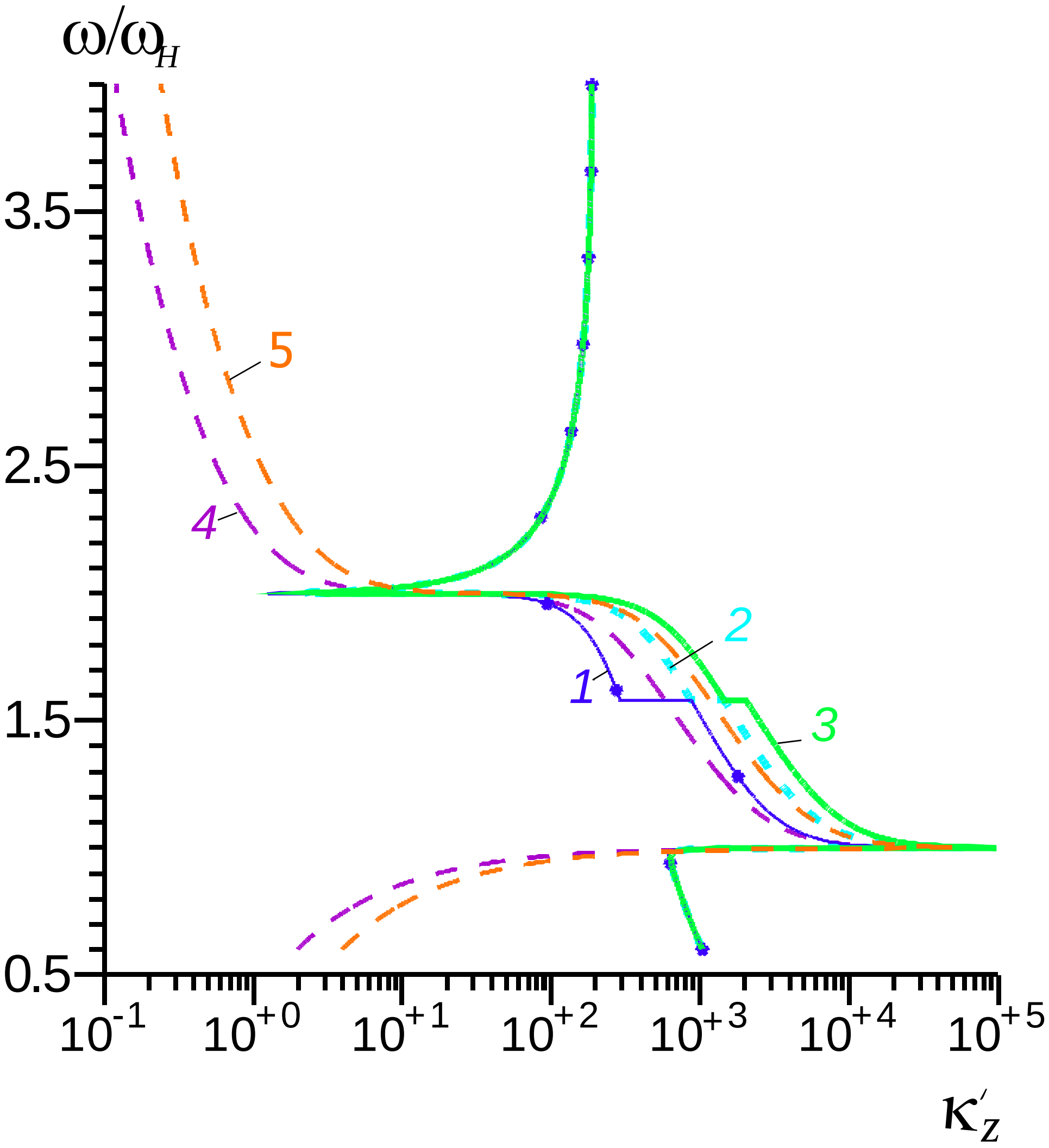

Fig. 1. The dispersion of deceleration $\kappa_z'$ at $k_y=0$ for the free layer (curves 1-3) according to equation (7) and the shielded layer (curves 4,6) according to equation (6) for different values of $n$: $n=1$ (1,4); $n=2$ (2,5), $n=3$ (3), $t=0.1$ mm

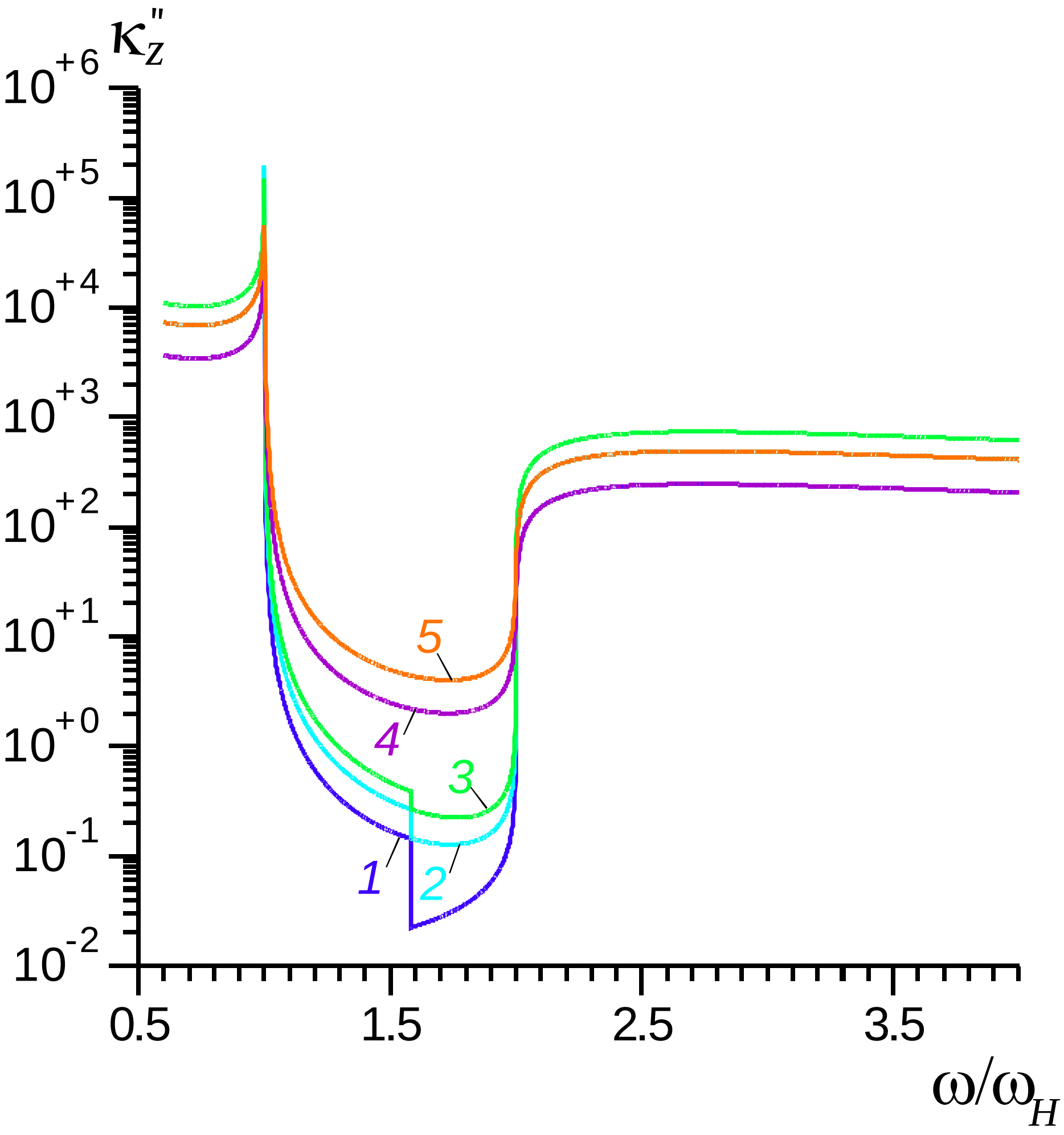

Fig. 2. Negative normalized losses $-\kappa_z''$ for curves Fig. 1 (the numbering of the curves is the same as in Fig. 1)

For a metallized (ideally shielded) ferrite plate, it is possible to put $k_x = n\pi / t$, and then from FE we obtain an accurate DE during shielding

$$\kappa_{z\pm} = \sqrt{B/2 \pm \sqrt{B^2/4 - C}}, \tag{2.8}$$

in which $B = 2\varepsilon\mu - (\mu + 1)\kappa_x^2$, $C = (\mu\kappa_x^2 - \varepsilon\mu_\tau^2)(\kappa_x^2 - \varepsilon)$. The two branches of this equation for $n$=1 and 2 are plotted in Fig. 3, 4. Waves with a value of “+” in (8) are slower and more consistent with MSA. For them, there is a section of straight waves with large losses just below the frequency $\omega_H$, and in the rest of the area the waves are reversed, which is indicated in Fig. 4 by dashed lines. Above the frequency $\omega_0$, they are fast. Waves with the “–” sign are reversed everywhere, less slowed down at $\omega_H$, and almost immediately turn into fast waves up to a frequency $\omega_0$ above which they become slow with a slight deceleration.

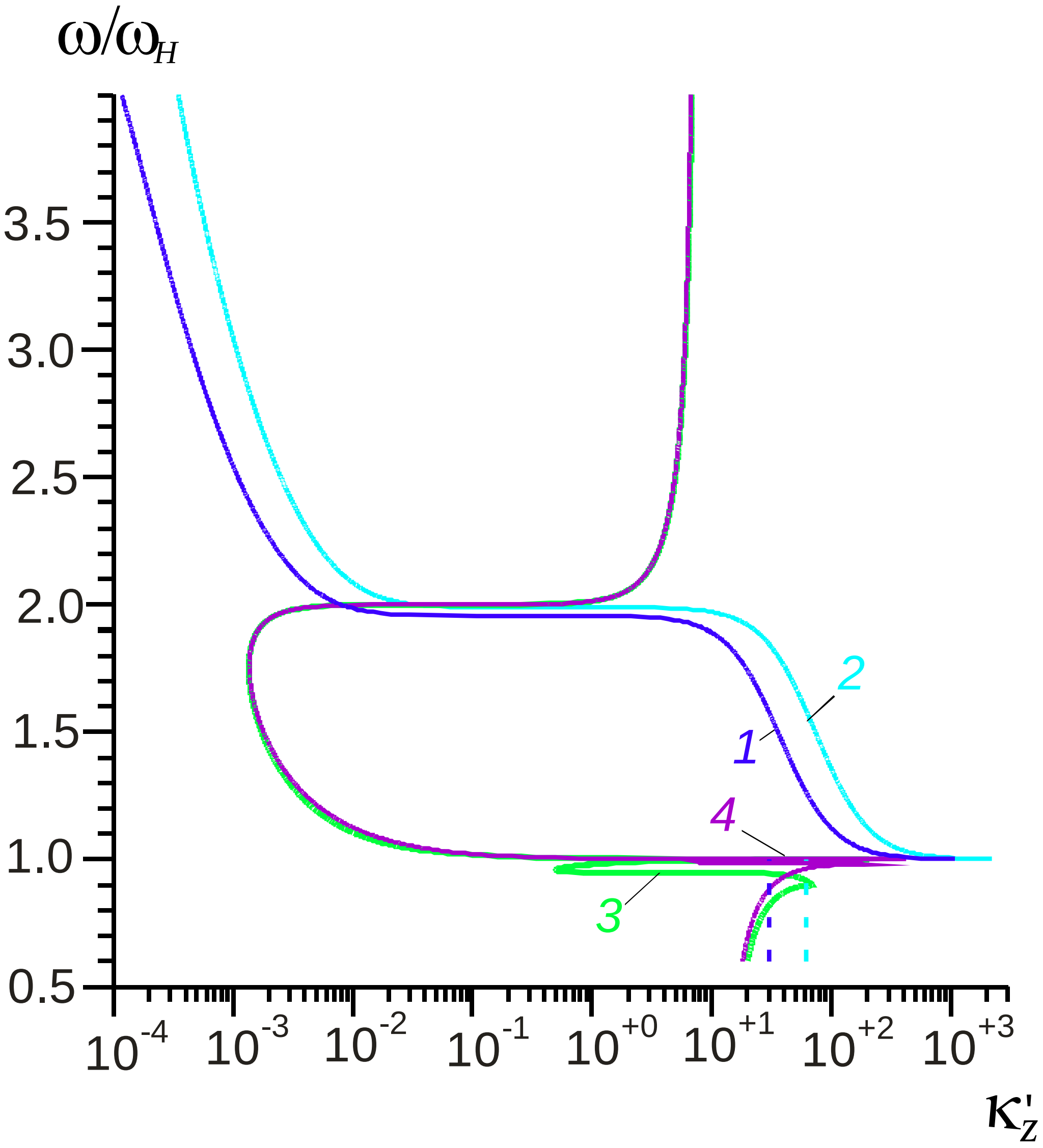

Fig. 3. The dispersion of deceleration according to equation (8) for the root with the sign “+” (curves 1,2) and “–” (3,4) for different $n$: $n=1$ (curves 1,3); n=2 (curves 2,4). $t=0.1$ mm

It follows from the formula that adding $k_y$ will lead to an increase in $k_x$, which is equivalent to changing $n$ and slowing down the waves with a plus sign, while the losses also change. The wave vector in dissipative structures will be represented as $\mathbf{k} = \mathbf{k}' - i\mathbf{k}''$. The phase moves along the direction $\mathbf{k}'$, and the wave fades along $\mathbf{k}''$. These directions generally do not coincide. If the angle between them is sharp, the wave is forward. If it is blunt, the wave is backward [25,26,32].

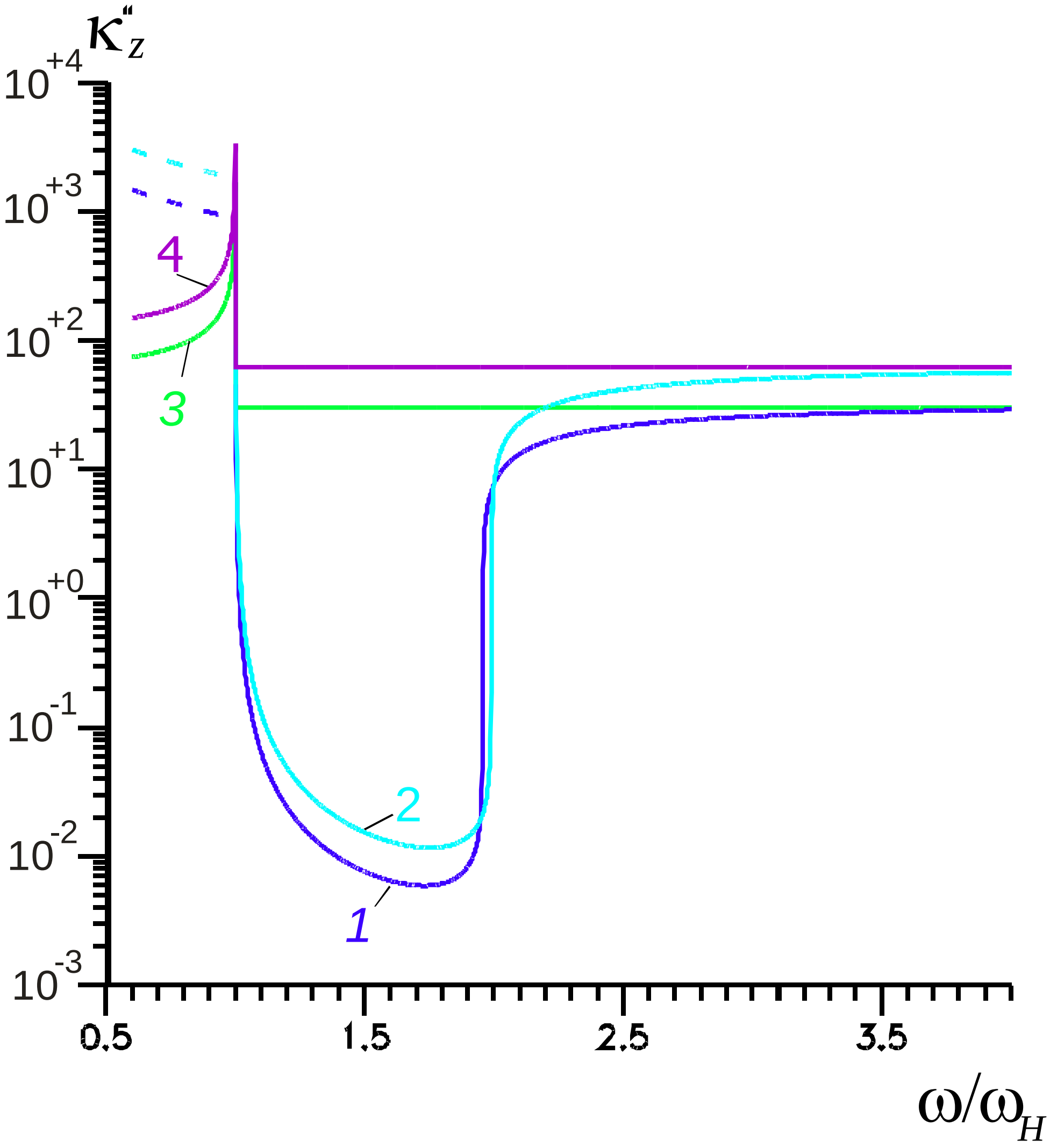

Fig. 4. Normalized losses $\kappa''_z$ for forward waves (solid curves) and $-\kappa''_z$ for backward waves (dashed curves) according to equation (8) for curves in Fig. 3: $n=1$ (curves 1, 3, 5, 7) and $n=2$ (2, 4, 6, 8); branches with a “+” sign (curves 1-4) and with the “–” sign (5-8), $t=0.1$ mm. The reverse branches are shown by dashed curves of the same color

Consider the value $k_{0x} = \sqrt{k_0^2 - (k'_z - ik''_z)^2}$ in a vacuum outside the film. For a fast wave $k_0^2 > k_z'^2$ with low losses, we have $k_{0x} = \sqrt{k_0^2 - k_z'^2 + 2ik'_z k''_z} = \sqrt{k_0^2 - k_z'^2} + ik'_z k''_z / \sqrt{k_0^2 - k_z'^2}$. If $k'_z k''_z > 0$, the wave is forward. At $x>$t, it is leakage, and its amplitude increases along the $x$ axis. The growth of the outflow wave along $x$ is associated with its attenuation along $z$ [26]. Namely, waves with a larger amplitude arrive at more distant points. If $k'_z k''_z < 0$, the wave is backward. At $x>$t, it is also leakage, and its amplitude decreases along the $x$ axis. This means that energy from the vacuum flows into the film. For a slow wave $k_0^2 < k_z'^2$ with low losses, we have $k_{0x} = -i\sqrt{k_z^2 - k_0'^2 - 2ik_z'k_z''} = -i\sqrt{k_z'^2 - k_0^2} - k_z'k_z''/\sqrt{k_z'^2 - k_0^2}$ . If $k_z'k_z'' > 0$, the wave is a surface forward. It fades away from the surface. However, its phase runs towards the film from the vacuum. This means that the wave is flowing in: energy from the vacuum flows into the film. If $k_z'k_z'' < 0$, the surface wave is backward. It fades away from the surface. However, its phase runs from the film into the vacuum. When the wave is moving at an angle to the field, you cannot arbitrarily set $k_y$, for example, as a real value. It is necessary to introduce a complex wave vector along the motion and determine it. However, this is an approximate approach, since the real and imaginary parts of this vector may have different directions. This means the movement of phase and energy in different directions. Let's consider a different approach in this case. Let the phase of the wave move at an angle $\theta$ to the $z$ axis and to the magnetic field, i.e. the vector $\mathbf{k}'$ is an angle $\theta$ with the $z$ axis. Let's switch to a coordinate system $(y', z')$ with an axis $z'$ along the direction $\mathbf{k}'$. The transition is carried out by the rotation matrix $(x, y', z') = \hat{T}_x \cdot (x, y, z)$ relative to the $x$-axis at an angle of $\theta$, formula (A12). The matrix is unitary: $\hat{T}_x^{-1}(\theta) = \hat{T}_x(-\theta)$. The MPT is transformed as well as its components have the form (strokes are omitted for convenience): $\mu_{xx} = \mu$, $\mu_{xy} = -\mu_{yx} = -i\beta\cos(\theta)$, $\mu_{xz} = -\mu_{zx} = -i\beta\sin(\theta)$, $\mu_{yy} = \mu\cos^2(\theta) + \sin^2(\theta)$, $\mu_{yz} = \mu_{zy} = (\mu - 1)\cos(\theta)\sin(\theta)$, $\mu_{zz} = \mu\sin^2(\theta) + \cos^2(\theta)$. Instead of the last three Maxwell equations, we should now take $-\partial_z E_y = -ik_0(\mu h_x + \mu_{xy}h_y + \mu_{xz}h_z)$, $\partial_z E_x - \partial_x E_z = -ik_0(\mu_{yx}h_x + \mu h_y + \mu_{yz}h_z)$, $\partial_x E_y = -ik_0(\mu_{zx}h_x + \mu_{zy}h_y + \mu_{zz}h_z)$. We won't get the full matrix, so we immediately set $k_y = 0$ (in the new coordinate system). The matrix and FE for this case are given by formulas (A13), (A14).

Consider the motion at an angle to the field for a shielded plate, i.e. again we assume $k_x = n\pi / t$. Thus, we narrow down the possible range of waves, excluding surface waves. If we enter a vector $\mathbf{q} = \mathbf{z}_0\kappa_z + \mathbf{y}_0\kappa_y$ in the original coordinate system before the rotation, i.e. $\kappa_z = q\cos(\theta)$, $\kappa_y = q\sin(\theta)$, then we get the FE

$$\det\begin{bmatrix} q^2 - \varepsilon\mu & -\kappa_x q\sin(\theta) + i\varepsilon\beta & -\kappa_x q\cos(\theta) \\ -\kappa_x q\sin(\theta) - i\varepsilon\beta & \kappa_x^2 + q^2\cos^2(\theta) - \varepsilon\mu & -q^2\cos(\theta)\sin(\theta) \\ -\kappa_x q\cos(\theta) & -q^2\cos(\theta)\sin(\theta) & \kappa_x^2 + q^2\sin^2(\theta) - \varepsilon \end{bmatrix} = 0. \tag{2.9}$$

Assuming in (A14) and substituting the values of the transformed MP components, we see that DE (A14) and (9) do not coincide. There will be a match only if $\theta = 0$, as well as in the absence of anisotropy (magnetic field). DE (A14) should be considered correct. For him we have $q = \sqrt{B \pm \sqrt{B^2/4 - C}}$, and

$$B = \varepsilon\left(\mu + \mu_{xz}^2/\mu_{zz} - \mu_{yz}^2/\mu_{zz} + \mu_{yy}\right) - \kappa_x^2\left(\mu/\mu_{zz} + 1\right),$$

$$\begin{aligned} C = \left(\kappa_x^2 - \varepsilon\mu_{yy}\right)\left[\kappa_x^2\mu/\mu_{zz} - \varepsilon\left(\mu + \mu_{xz}^2/\mu_{zz}\right)\right] - \\ - \varepsilon\mu_{xy}^2\left(\kappa_x^2/\mu_{zz} - \varepsilon\right) + \varepsilon\mu\left(\varepsilon\mu_{yz}\right)^2/\mu_{zz} = 0 \end{aligned}.$$

Note the difference between FE and WE. The latter is not obtained from Fe at $k_0^2 \to 0$, since these equations follow from different Maxwell equations: the first from $\nabla \times \mathbf{H} = ik_0\varepsilon\mathbf{E} \to 0$, and the second from $\nabla \cdot \nabla \times \mathbf{E} = 0 = -ik_0\nabla \cdot \hat{\mu}H$. Therefore, the WE does fallows from FE by the limit $k_0^2 \to 0$. In reality, metallization has little effect on volumetric MSWs. In the MSA (near the frequency $\omega_H$) , we can take $B \approx -\mu\left(\kappa_x^2 + \kappa_y^2\right)$, $C = \mu\left(\kappa_x^2 + \kappa_y^2\right)\left(\kappa_x^2 + \kappa_y^2\right)$. Assuming in it $k_x = n\pi/t$, $\mu = -|\mu|$, we will find from the FE (at $k_y$ =0) the initial approximation for a slow wave $\kappa_{z+}^2 \approx B/2 + \sqrt{B^2 + 4|\mu|\kappa_x^4}/2$. You can take $\kappa_{z+}^2 \approx \left(|\mu| + 1\right)\left(n\pi\right)^2/\left(k_0 t\right)^2$. Waves with a minus sign will be evanescent. Near the frequency $\omega_H$, the solution $\kappa_{z+}^2$ tends to infinity. Below this frequency $\kappa_{z+}^2 \approx 0$. At a frequency where $|\mu| = 1$, the deceleration is significantly reduced: $B = -2\varepsilon$, $C = -\left(\kappa_x^4 - \varepsilon^2\right)$, and $\kappa_{z+}^2 = \kappa_x^2 - \varepsilon$. At the frequency $\omega_0$ where $\mu = 0$ we have $C = \varepsilon\left(\omega_0/\omega_H\right)^2\left(\kappa_x^2 - \varepsilon\right)$, the wave is strongly attenuated, but still slow: $\kappa_{z+}^2 = -\kappa_x^2/2 - i\left(\omega_0/\omega_H\right)\sqrt{\kappa_x^2\varepsilon - \varepsilon^2}$ (The MSA gives $\kappa_{z+}^2 = 0$). A further increase in frequency leads to a decrease in deceleration. At very high frequencies, the metallized plate turns into a dielectric waveguide. At each frequency, it has a finite number of direct propagating modes and an infinite number of evanescent modes (without taking into account the dissipation in the dielectric). This suggests that backward VMPs should turn into forward ones with increasing frequency. If there is no metallization of the dielectric, the modes of the dielectric waveguide can be slow, fast leakage, forward and backward [26]. As the frequency decreases and $\mu$ passes through infinity, we immediately have $k_{z+}^2 < 0$. When losses are taken into account, the deceleration at the frequency $\omega_H$ is large, but finite, and with decreasing frequency it decreases sharply, and the wave becomes fast.

Assuming $\kappa_z = 0$, we obtain from FE $\kappa_x^2 + \kappa_y^2 = \varepsilon$, and $\kappa_y^2 = \varepsilon\mu_\tau^2/\mu - \kappa_x^2$. The first corresponds to the E-wave in the dielectric plate. The second is the surface MSW or H-wave (classification relative to the *y*-axis of propagation). In [7], these waves are classified as TH and TE. In this case, due to the separation of the equations, there is a strict solution for both waves for a free ferrite plate. In particular, for the H-wave we have DE [7]

$$\tanh\left(k_0 t\sqrt{\kappa_y^2 - \varepsilon\mu_\tau^2/\mu}\right) = -\frac{2\mu\sqrt{\kappa_y^2 - 1}\sqrt{\kappa_y^2 - \varepsilon\mu_\tau^2/\mu}}{\kappa_y^2\left(1+\mu_\tau^2\right) - \left(\mu\varepsilon + \mu_\tau^2\right)} = \gamma . \tag{2.10}$$

MSA gives $\kappa_y = \operatorname{arcth}\left(-2\mu/\left(1+\mu_\tau^2\right)\right)/\left(k_0 t\right)$. With dissipation, the arctangent argument cannot be equal to one, i.e. $\kappa_y$ is always finite. Note that removing the magnetic field leads (10) to the equation. With dissipation, the arctangent argument cannot be equal to one, i.e. it is always finite. Note that removing the magnetic field leads (10) to the equation

$$\tan\left(k_0 t\sqrt{\varepsilon - \kappa_y^2}\right) = -\frac{2\sqrt{\kappa_y^2 - 1}\sqrt{\varepsilon - \kappa_y^2}}{2\kappa_y^2 - \left(\varepsilon + 1\right)} .$$

This is the case of DE of H-wave in a dielectric layer (waveguide). At low frequencies, it can have a solution in the form of a slow wave with losses [26]. For extremely low frequencies $\beta \approx 0$, $\mu \approx \mu(0) = 1 + \omega_M/\omega_H$, and equation (10) takes the form $\kappa_y^2 = 1 + \left[\varepsilon + \mu(0) - \kappa_y^2\left(1+\mu^2(0)\right)/\mu(0)\right]^2\left(k_0 t/2\right)^2$. The addition to unity is small, so the wave travels at almost the speed of light, and on the right side of the formula you can put $\kappa_y^2 = 1$. For the other wave, the DE is given in [26]. At $\kappa_y \to \infty$ according to (10) $\gamma\left(\omega, \kappa_y\right) \to 1 = -2\mu/\left(1+\mu_\tau^2\right)$ , from where we get the frequency of maximum deceleration $\omega = \omega_1 = \omega_H + \omega_M/2$. However, in the presence of losses, deceleration cannot be infinite, and the frequency of its maximum increases. At high slowdowns $\gamma$ it almost does not depend on $\kappa_y$, so the solution is convenient to look in the form $\kappa_y = \sqrt{\varepsilon\mu_\tau^2/\mu + \operatorname{arcth}^2\left(\gamma\left(\omega,\kappa_y\right)/\left(k_0 t\right)^2\right)}$. At extremely high decelerations and extremely low losses $\gamma = -2\mu/\left(1+\mu_\tau^2\right) = 1$, $\kappa_y = \operatorname{arcth}\left(-2\mu/\left(1+\mu_\tau^2\right)\right)/\left(k_0 t\right)$, and we obtain the frequency of maximum deceleration $\omega = \omega_1 = \omega_H + \omega_M/2$ in MSA. The control value for it can be written in the form, taking into account the dissipation

$$\omega^2 = \tilde{\omega}_H\left(\tilde{\omega}_H + \omega_M\right) + \omega_M^2/\left[2\left(1+\coth\left(k_y t\right)\right)\right], \tag{2.11}$$

$\tilde{\omega}_H = \omega_H\left(1 + i\alpha\omega\right)$. The specified frequency also follows from it. However, for equation (10), the maximum deceleration is finite, and its frequency is somewhat different. At the frequency $\omega_0$ the MP $\mu$ turns to zero, and the tangent in (10) turns to one, so that the right side of (10) is equal to one it must be $\left[\kappa_y^2\left(1+\mu_\tau^2\right) - \left(\mu_\tau^2\right)\right]^2 = 4\left|\mu\right|\left(\kappa_y^2 - 1\right)\varepsilon\mu_\tau^2$. Assuming $\left|\mu\right| = 0$ we find

$\kappa_y^2 = (\mu_\tau^2)/(1+\mu_\tau^2) \sim 1$. The MSA gives in this case $\kappa_y^2 = 0$, which indicates its inapplicability [7]. A further increase in frequency leads to an increase in deceleration, it reaches a maximum, and then decreases. Consider the case $\kappa_y^2 = \varepsilon\mu_\tau^2/\mu$, $\omega > \omega_2$. Then from (10) it follows $k_0 t = 2\mu\sqrt{\kappa_y^2 - 1}/\left[\mu\varepsilon + \mu_\tau^2 - \kappa_y^2\left(1+\mu_\tau^2\right)\right]$. It 's clear that $\kappa_y^2 = 1+\delta^2$, where $\delta^2 \ll 1$. In this case $k_0 t = 2\mu\delta/\left[\mu\varepsilon - 1 + \left(\mu_\tau^2 - 1\right)\right] \ll 1$, the deceleration of the wave is close to unity. It will be $k_0 t = 2\mu\sqrt{\kappa_y^2 - 1}/\left(\mu\varepsilon - \kappa_y^2\right)$ on the frequency $\omega_2$. The deceleration is easy to find, but since $\mu \sim 1$, $\varepsilon = 14$, then you can take an approximation $\kappa_y^2 = 1 + (k_0\varepsilon t)^2/4$. The MSA with $k_z=0$ gives $\kappa_x^2 + \kappa_y^2 = 0$. The surface wave along $y$ will be at $\kappa_x^2 < 0$. Note that this follows from the first FE at $k_0^2 \to 0$, which has the form $k_y = \sqrt{k_0^2 - k_x^2} = \sqrt{k_0^2 + \left|k_x^2\right|}$. However, there it is a wave of a dielectric waveguide. The MSA gives a DE for a surface MSW in a free plate, which can also be written as (11) [3], from which the domain of its solution $\omega_0 < \omega < \omega_1 = \omega_0 + \omega_M/2$ immediately follows. In the neighborhood of $\omega_0$, the formula also gives an infinitesimal deceleration. From the second FE, we obtain a large deceleration $\kappa_y = \sqrt{\varepsilon\mu_\tau^2/\mu + \left|\kappa_x^2\right|}$ for the surface wave under the conditions $\kappa_x^2 < 0$ , $\left|\kappa_x^2\right| \gg 1$. However, FE alone is not enough, it is necessary to determine the deceleration from the DE, and then FE allows you to determine the $\kappa_x$. It will be $\mu_\tau^2 = 0$ on the frequency $\omega_2 = \omega_H + \omega_M$, and the result is the same as WE. The DE in the MSA gives $\kappa_y \approx 0$, therefore $\kappa_x \approx 0$. Since the value $\mu_\tau^2/\mu$ is negative in the region $\omega_0 < \omega < \omega_2$ and varies from minus infinity to zero, the value $\left|\kappa_x^2\right|$ cannot be large in the neighborhood of $\omega_0$. The movement at an angle to the field leads to a complication of the control system. But formally, it has the form (3) with a transmission matrix $\overleftrightarrow{T}^{\mu}(t) = \exp\left(k_0 t \overleftrightarrow{A}^{\mu x}\right)$. Only the matrix $\overleftrightarrow{A}^{\mu x}$ differs .

We also give a view of the matrix, FE and DE in the case when the magnetic field is directed perpendicular to the plate located in the $(x,y)$ plane. In this case, taking into account the demagnetizing factor, it is necessary to take $\omega_H = \mu_0\gamma_e\left(H_{0z} - M_0\right)$. Nothing prevents us from taking the $x$-axis as the direction of propagation, i.e., put $k_y=0$ again. The transmission matrix has the form $\hat{T}^{\mu z}(z) = \exp\left(\hat{A}^{\mu z} k_0 z\right)$ and connects the waves at different points of $z$:

$$\vec{A}^{\mu z} = \begin{bmatrix} 0 & -i\left(\mu - \kappa_x^2/\varepsilon\right) & 0 & \beta \\ -i\varepsilon & 0 & 0 & 0 \\ 0 & \beta & 0 & i\mu \\ 0 & 0 & i\left(\varepsilon - \kappa_x^2\right) & 0 \end{bmatrix}. \tag{2.12}$$

The FE takes the form $k_x^4 - k_x^2 B + C = 0$ where $B = \left((\mu+1)\left(k_0^2\varepsilon\mu - k_z^2\right)/\mu - k_0^2\beta^2/\mu\right)$, $C = \left(k_0^2\varepsilon\mu - k_z^2\right)^2/\mu - k_0^4\varepsilon\beta^2/\mu$. The difference now is that the wave resistances outside the layer for waves along $z$ have the form $\rho_{0e} = \sqrt{k_0^2 - k_x^2}/k_0$, $\rho_{0h} = k_0/\sqrt{k_0^2 - k_x^2}$, and DE has the form (5) at $k_y = 0$. When $k_0 \to 0$ we get $B = -k_z^2(\mu+1)/\mu$, $C = k_z^4/\mu$. When MN $\mu$ is small in modulus and negative, then $B = -k_z^2/\mu$, $B^2 >> |C|$, $k_x^2 = -k_z^2/\mu$. In the magnetostatic approximation, as well $k_z^2 + \mu k_x^2 = 0$, and with strong deceleration and negative $\mu$, the value $k_z^2$ is large and real. The DE in the MSA has the form [3] $\tan(k_z d) = 2k_z/\left(k_z^2 - 1\right)$, $k_z = \sqrt{-\mu k_x}$. With infinitely large deceleration, the tangent vanishes, $k_z = \sqrt{-\mu k_x^2} = n\pi/t$, and from this $k_x^2 = -(n\pi/t)^2/\mu$. The endless slowdown in MSA will be at $\omega = \omega_0$. In this case, the field from the film does not penetrate into the vacuum (magnitude $\exp(-k_{0z}(z-t)) = 0$ ), i.e. the case of perfectly conductive screens $\omega = \omega_H$ is realized. It follows from this fact that at the frequency $\omega = \omega_H$ for the shielded film should be $k_x = 0$, i.e. the wave is infinitely fast. For a free film, at the frequency $\omega = \omega_H$ should also be $k_x = 0$, while the field is completely out of the film, and the value $k_z$ is not determined. Losses should be taken into account to determine it. However, for a free film, this case is not realized in reality, since the MSA is not applicable. Both with a positive MP $\mu$ and with an imaginary $k_z$ the DE in SME does not provide solutions in the form of slow waves. In the region of large negative $\mu$ values, just above the frequency $\omega_H$, the value $k_z$ becomes small, $\beta^2/\mu \approx \mu$, and the FE takes on the form $k_x^4 - k_x^2 k_0^2(\varepsilon-1)\mu + k_0^4\varepsilon\mu(\varepsilon-1) = 0$. If $\varepsilon \approx 1$, We get $k_x = 0$ right away . In the general case, we have two roots

$$k_x^2 = \frac{k_0^2(\varepsilon-1)\mu}{2} \pm \frac{k_0^2(\varepsilon-1)\mu}{2}\left(1 - \frac{2\varepsilon}{(\varepsilon-1)\mu}\right).$$

For the first root $k_{x+}^2 = k_0^2(\varepsilon-1)\mu - k_0^2\varepsilon < 0$, and the wave is evanescent. For the second root $k_{x-}^2 = k_0^2\varepsilon$, and the wave is slightly slow.

As for the electrodynamic DEl, it can also be obtained by expressing the components in terms of the longitudinal components $E_x$ and $h_x$, formulas (A15). Since the solution along the $z$ axis was sought in the form of a dependence $\exp(-ik_z z)$, changing the direction of the wave along this coordinate requires replacing it with $\exp(ik_z z)$, which is equivalent to changing the sign of $k_z$. Those coefficients in which $k_z$ enters with an odd degree are indicated by a sign $\pm$. This means that for waves of a different direction, their sign should be changed, for example as $\alpha_{yx}^{-} = -\alpha_{yx}^{+}$. The waves are hybrid and do not separate. Let $h_x = 0$. Then we have three tangent components $E_y = \rho_{ex}\alpha_{zx}E_x = \tilde{\alpha}_{yx}E_x$, $h_y = \alpha_{yx}E_x$, where $\tilde{\alpha}_{yx} = \rho_{ex}\alpha_{zx}$, and two normal ones $E_z = \rho_{ex}\alpha_{yx}E_x$, $h_z = \alpha_{zx}E_x$, and $E_y / h_z = E_z / h_y = k_x / (k_0 \varepsilon) = \rho_{ex}$. These are two E-waves of different polarizations ($E_x$,$E_y$,$h_z$ and $E_x$,$E_z$,$h_y$), but traveling in different directions of the $x$ axis ($E_z$ and $h_y$ form the left triple with $E_x$). These waves cannot be matched with the E and H waves along the $z$ axis in a vacuum and excited independently, since there are only three components in the planes $z = 0, t$. More interesting is the H-wave with components $E_y = (\beta_{zx} - \rho_{ez})h_x$, $E_z = \rho_{ex}\beta_{yx}h_x$, $h_y = \beta_{yx}h_x$, $h_z = \beta_{zx}h_x$, for which $E_x = 0$. For her $E_y / h_z = \tilde{\rho}_{yz} = 1 - \rho_{ez} / \beta_{zx}$, $E_z / h_y = \rho_e$, and we have denoted $\tilde{\rho}_{tx}^{\pm} = \beta_{zx}^{\pm} - \rho_{ez}^{\pm}$, $\tilde{\rho}_{zx} = \rho_{ex}\beta_{yx}$. It also cannot be matched with two waves E and H in a vacuum along the $z$ axis due to the presence of three components in the plane, so it can only be excited together with the E waves. Now inside the film, omitting the dependence $\exp(-ik_x x)$, we have $E_x(z) = E_+ \exp(-ik_z z) + E_- \exp(ik_z z)$, $h_x(z) = h_+ \exp(-ik_z z) + h_- \exp(ik_z z)$. We get on the upper side of the film (layer)

$$E_x(t) = E_+ \exp(-ik_z t) + E_- \exp(ik_z t),$$

$$\begin{aligned} & h_y(t) = \alpha_{yx}^{+} E_+ \exp(-ik_z t) - \alpha_{yx}^{+} E_- \exp(ik_z t) \\ & + \beta_{yx}\left(h_+ \exp(-ik_z t) + h_- \exp(ik_z t)\right) \end{aligned},$$

$$\begin{aligned} & E_y = \tilde{\alpha}_{yx}\left(E_+ \exp(-ik_z t) + E_- \exp(ik_z t)\right) + \\ & + \tilde{\rho}_{yx}^{+} h_+ \exp(-ik_z t) - \tilde{\rho}_{yx}^{+} h_- \exp(ik_z t) \end{aligned}, \tag{2.13}$$

$$h_x(t) = h_+ \exp(-ik_z t) + h_- \exp(ik_z t).$$

On the lower side in formulas (13), we must put $t$=0. Relations (13) are represented as a $\overset{\leftrightarrow}{U}(t)$ 4x4 matrix acting on a 4-column vector $u = (E_+, E_-, h_+, h_-)$. In this case the result of the action of this matrix gives the components in the sequence $E_x(t)$, $h_y(t)$, $E_y(t)$, $h_x(t)$ . These components can be represented as the amplitudes of E-waves and H-waves in a vacuum along the $z$ axis, and $h_y(t) = E_x(t) / \rho_{0e}$, $h_x(t) = -E_y(t) / \rho_{0h}$. By virtue of its independence from $y$ , the first wave has three components $E_z$, $E_x$ and $h_y$, and the second also has three $h_z$, $h_x$, and $E_y$. The wave resistances in vacuum are equal to $\rho_{0e} = 1/\rho_{0h} = \sqrt{k_0^2 - k_x^2}$ and for slow waves they are imaginary, i.e. the wave outside the film is surface, and inside is volumetric. We have relations $\overset{\leftrightarrow}{U}(t)u = v(t)$ where $v(t) = \left(E_x(t), E_x(t)/\rho_{0e}, E_y(t), -E_y(t)/\rho_{0h}\right)$ is 4- vector . Assuming $t$=0, we have $\overset{\leftrightarrow}{U}(0)u = v(0)$. Since $u = \overset{\leftrightarrow}{U}^{-1}(t)v(t)$, we get four equations connecting arbitrary constants $E_x(t)$, $E_y(t)$, $E_x(0)$, $E_y(0)$. Therefore, the determinant of the system is zero and determines DE. It is not difficult to obtain an explicit form of DE by calculating the determinant, but it is very cumbersome. It will include values $\tan(k_z t)$ where $k_z$ is related to with $k_x$ by FE. In this case, it is more convenient to use the matrix $\overset{\leftrightarrow}{A}^{\mu z}$ (11) and obtain the layer transfer matrix $\overset{\leftrightarrow}{T}^{\mu z} = \exp\left(k_0 t \overset{\leftrightarrow}{A}^{\mu z}\right)$, and then use the remote control type (5). However, the solution can be simplified. The simplification of the DE occurs when expressing the tangent $\tan(k_z t)$ in terms of the tangent $\tan(k_z t/2)$ of the half argument. The resulting quadratic equation relatively $\tan(k_z t/2)$ has two solutions. The first determines the waves with an electric wall in the middle of the film, and the second determines the waves with a magnetic one. Let's get these equations. Let's move the origin to the center of the film. Then for the electrical wall $E_x(z) = E_{x0}\sin(k_z z)$, $h_x(z) = h_{x0}\cos(k_z z)$. This means $E_+ = -E_- = iE_{x0}/2$, $h_+ = h_- = h_{x0}/2$. We have the matching conditions

$$E_x(t/2) = E_{x0}\sin(k_z t/2),$$

$$h_y = E_x(t/2)/\rho_{0e} = i\alpha_{yx}^{+}E_{x0}\cos(k_z t/2) + \beta_{yx}h_{x0}\cos(k_z t/2), \tag{2.14}$$

$$E_y(t) = \tilde{\alpha}_{yx}E_{0x}\sin(k_z t/2) - i\tilde{\rho}_{yx}^{+}h_{0x}\sin(k_z t/2),$$

$$h_x = -E_y(t)/\rho_{0h} = h_{x0}\cos(k_z t/2).$$

Substituting the first equation into the second, we get

$$E_{x0}\left[\sin(k_z t/2)/\rho_{0e} - i\alpha_{yx}^{+}\cos(k_z t/2)\right] = \beta_{yx}h_{x0}\cos(k_z t/2). \tag{2.15}$$

Substituting the third equation into the fourth, we get

$$-\tilde{\alpha}_{yx}E_{0x}\sin(k_z t/2)/\rho_{0h} = h_{x0}\left[\cos(k_z t/2) - i\tilde{\rho}_{yx}^{+}\sin(k_z t/2)/\rho_{0h}\right]. \tag{2.16}$$

Dividing (16) by (17), we get DE:

$$\rho_{0h} = i\tilde{\rho}_{yx}^{+}\tan(k_z t/2) + \frac{\tilde{\alpha}_{yx}\beta_{yx}\tan(k_z t/2)}{i\alpha_{yx}^{+} - \tan(k_z t/2)/\rho_{0e}} = Z(k_0, k_x), \tag{2.17}$$

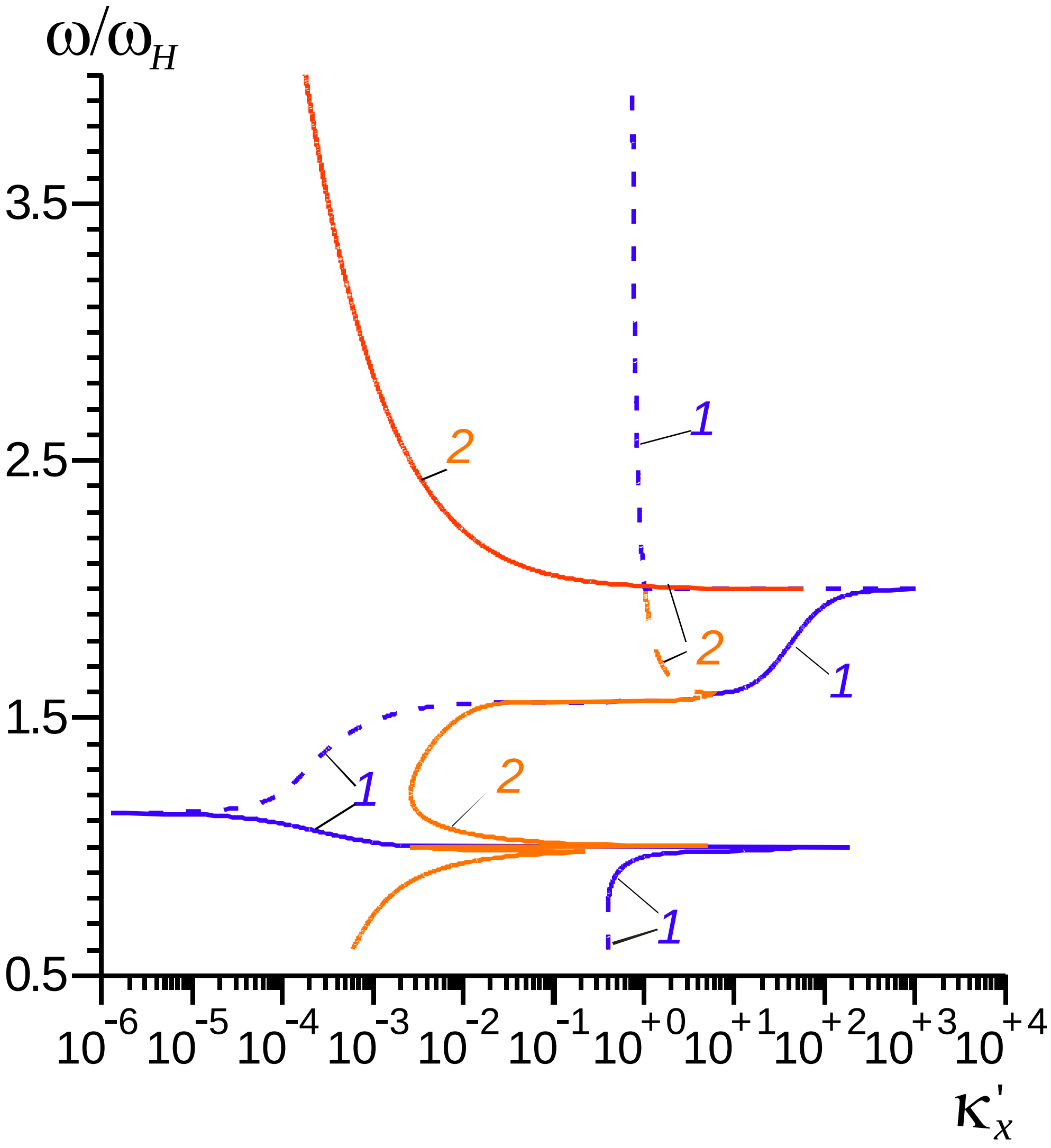

Fig. 5. Forward (solid curves) and backward (dashed curves) dispersion branches of the $k'_x$ deceleration for a normally magnetized shielded plate with a thickness of 1 mm: curves 1-3 correspond to the “+” sign in FE, curves 4, 5 to the "–” sign, $n$=1

or $\kappa_x = k_x / k_0 = \sqrt{1 - Z^{-2}(k_0, k_x)}$. This is very convenient for iterations if $k_x$ is defined precisely enough. Another form can be obtained by expressing from the quadratic equation (17) $\tan(k_z t/2) = f_{\pm}(k_0, k_x)$. The solution leads to several branches for which $n$=0,1,2,..., $k_z = 2\arctan(f_{\pm}(k_0, k_x))/t + 2n\pi/t$. In addition DE (17), it is possible to obtain a DE with a magnetic wall. It differs in that sines are replaced by cosines and vice versa. If both surfaces of the film are shielded by a perfectly conductive screen, then $k_z = n\pi/t$, and from FE the DU follows $k_x^2 = B/2 \pm \sqrt{B^2/4 - C}$, $B = \left((\mu+1)\left(k_0^2\varepsilon\mu - k_z^2\right)/\mu - k_0^2\beta^2/\mu\right)$, $C = \left(k_0^2\varepsilon\mu - k_z^2\right)^2/\mu - k_0^4\varepsilon\beta^2/\mu$. This solution is shown for $n$=1 in Fig. 5. On it, solid curves represent branches with forward waves, and dashed ones represent branches with backward waves. The forward and backward branches merge into each other regardless of the sign of the variance, while the forward branch corresponds to the forward volumetric MSW. It is also not difficult to get a solution when the screens are moved away by a distance of $d$.

## 3. 1D MAGNON CRYSTAL

### 3.1. Dispersion equation

The simplest 1D Magnon crystal (MC) consists of periodically repeating layers of ferrite and dielectric. The ferrite layer is described as in section 2 by a 4x4 transmission matrix. Two waves are possible in the dielectric layer: E and H, described by 2x2 transmission matrices. These matrices form a block-diagonal 4x4 layer transfer matrix (formulas (A16), (A17)). Multiplying this matrix with the transmission matrix of the YIG layer, we obtain the complete transmission matrix $\overleftrightarrow{T}(d) = \overleftrightarrow{T}_{\mu}(t)\overleftrightarrow{T}_{\varepsilon}(t_d)$ of the period. Denoting $X = \exp(i\varphi)$, we have $u(0) = Xu(d) = \overleftrightarrow{T}(d)u(d)$, and by virtue of the Floquet-Bloch conditions $u(0) = Xu(d)$ we get the DE $\left|X\hat{I} - \overleftrightarrow{T}(d)\right| = 0$. Hence we have four roots $X_n = \exp(i\varphi_n)$ and four branches $\varphi_k(d) = i\ln(X_k) + 2n\pi$ of the dispersion characteristic. The matrix $\overleftrightarrow{T}_{\mu}(t) = \exp(-A_{\mu}k_0 t)$ connects the 4-vectors $u(0) = (E_x(0), h_y(0), E_y(0), h_x(0))$ and $u(d) = (E_x(d), h_y(d), E_y(d), h_x(d))$. The most common case is the motion of a wave in MC at an angle to the $z$ axis with components $k_x$ and $k_y$ and when magnetized at an arbitrary angle to the axis. Then MP is determined from (2.1) by the rotation matrix relative to the $y$ axis by an angle $\theta$ in the $xz$ plane, (formula (A18)). We do not give the type of the MP tensor. The most difficult case corresponds to a YIG film and a semiconductor or metal layer. In this case, DP is also tensor. The general case is quite complicated if the transverse wave numbers are not zeros, i.e. the wave goes at an angle. In this case, in addition to the DU, an additional equation related to the energy motion is needed to determine the complex transverse wave vector [32]. We will consider the simplest case $k_x=k_y=0$ with magnetization along the $z$ axis. In this particular case, the structure may have a small effective component of the effective $\mu_{zz}^{ef}$ magnetic permeability as well as the property of a magnetic hyperbolic metamaterial [32]. Low-frequency hyperbolic dispersion is also possible in the case of periodic metamaterials with magnetized conductive layers.

### 3.2. A metamaterial with a low effective $\mu_{zz}^{ef}$

Let us consider special cases when a wave along z may have a small effective refractive index. For the case of low magnetic permeability, we assume $\mu' = 0$, or $\kappa'^{\mu} = -1$. Considering the relaxation frequency to be small, we obtain $\omega \approx \sqrt{\omega_H^2 + \omega_H \omega_M - \omega_r^2}$. Just below this frequency $\mu' < 0$, and in its vicinity, a mode with a small real part of the MP $\mu$ is performed. At the same time $\beta \approx 1 + \omega_M / \omega_H$. For permanent distribution we have $k_{z\pm} = k_0 \sqrt{\tilde{\varepsilon}\left(-i\mu'' \pm \left(1 + \omega_M / \omega_H\right)\right)}$. We obtain that the wave with $k_{z+}$ propagates with a slight attenuation, which is determined by $\mu''$. Wave with $k_{z-}$ is evanescent. The refractive index $n_{1,2}^{\pm} = k_{z\pm} / k_0$ can be introduced in the ferrite layer, and in the dielectric plate $n = \sqrt{\varepsilon}$. The simplest homogenization at small thicknesses results in a material with an effective refractive index $n_{ef}\left(\omega_{1,2}\right) = \left(t n_{1,2}^{\pm} + t_d \sqrt{\varepsilon}\right) / \left(t_m + t_d\right)$ for waves along a magnetic field.

Another case of low effective magnetic permeability can be realized at $\mu - \beta \approx 0$, $\beta = -\kappa^{\mu} \omega / \omega_H$. In this case $1 + \kappa^{\mu} + \kappa^{\mu} \omega / \omega_H \approx 0$, and the wave is fast and dissipative (due to the imaginary part of $\mu - \beta$), and the wave resistance is close to zero. This case corresponds to the frequency $\omega = \omega_H + \omega_M$, $\kappa^{\mu} = -1 / \left(2 + \omega_M / \omega_H\right)$. At the same time $\kappa^{\mu} = -1 / \left(2 + \omega_M / \omega_H\right)$. If $\omega_M = \omega_H$, then $\kappa^{\mu} = -1/3$, $\beta = 2/3$, $\mu - \beta = 0$, $\mu + \beta = 4/3$. If $\omega_M = 2\omega_H$, then $\kappa^{\mu} = -1/4$, $\beta = 3/4$, $\mu - \beta = 0$, $\mu + \beta = 3/2$. The right wave is fast fading, the left wave is slightly slow. If $\omega_H >> \omega_M$, then $\kappa^{\mu} \approx -\left(1/2 - \omega_M / \left(4\omega_H\right)\right)$**,** $\beta = 1/2 + \omega_M / \left(4\omega_H\right)$, $\mu - \beta \approx 0$, $\mu + \beta = 1 + \omega_M / \left(2\omega_H\right) \approx 1$. Both waves are fast, and at $\omega_M >> \omega_r$ the second wave fades slightly. The first case implements the MNZ (mu near zero) material. The condition $\mu - \beta < 0$ occurs at a frequency slightly lower than the one considered. In this area, a MC with such a wave is a hyperbolic metamaterial [32]. For it, the longitudinal component $\mu_{zz} = 1$, and the effective transverse component $\mu_{\perp} = \left(t\left(\mu - \beta\right) + t_d\right) / d < 0$. The homogenized Fresnel equation take the form $k_z^2 / \mu_{\perp} + k_z^2 / \mu_{\perp} = k_0^2 \varepsilon_{ef}$, $\varepsilon_{ef} = \left(t\varepsilon + \tilde{\varepsilon} t_d\right) / d$.

By making the second film a semiconductor film rather than a dielectric one, it is possible to realize a mode when the components of the dielectric constant tensor in a magnetic field are small. This means fast waves in films. By homogenizing, we obtain a metamaterial with a low effective refractive index. Although such a metamaterial can be obtained without ferrite films, in this case its properties are controlled by a magnetic field. By placing such material in the aperture (opening) of the antenna, it is possible to control the radiation pattern [32].

## 4. NUMERICAL RESULTS

Above, explicit formulas were used to calculate the variance. However, in the general case, formulas are implicit, and equations of the type (2.5) should be used, requiring iterative solutions. It can be shown that for the obtained matrices $\overleftrightarrow{A}^{\mu x}$ and $\overleftrightarrow{A}^{\mu z}$ the eigenvalues $\lambda_j$ are simple, and then the exponent of the matrix can be written as an expansion (A19) [33]. With a small layer thickness, the exponent of the matrix is well calculated by series expansion using several terms, and then the algorithm (A19), which also requires solving the eigenvalue problem, becomes more complex. In Fig. 6 shows the results of solving DE (5) using the direct iteration method (DIM) method. For this equation, the DIM converges to the H-wave of the layer [26] perturbed by the magnetic field. In the absence of a magnetic field, the solutions are shown by dashed lines for $\varepsilon = 14$, $t=1$, 0.1 and $\varepsilon = 14$, $t=1$ (mm). The magnetoplasmon perturbed by the magnetic field corresponds to curves 1 for $t=1$ and 2 for $t=0.1$ (mm). At very low frequencies $\beta = 0$, $\mu = 1 + \omega_M / \omega_H$, and this wave is slow, has a negative dispersion, high losses, and with increasing frequency it becomes slightly slower with low losses. At extremely low frequencies $\omega \to 0$, the wave becomes fast. It is difficult to excite and detect such a wave [26]. When removing the magnetic field ($\omega_M = 0$), the dispersion of such waves is represented by dashed curves. Above the half-space (at high thickness), these waves are absent. In the presence of a magnetic field, the dispersion of the magnetoplasmon changes mainly in the region $\omega_0$, and with increasing thickness at low frequencies, it better corresponds to the dispersion of the H-polariton. Depending on the thickness, H-polariton waves can be either forward or reverse, although the dispersion at low frequencies is negative. For a magnetoplasmon, the wave is forward, except for the branch with extremely low deceleration, where it is reversed.

It is difficult to excite and detect such a wave [26]. When removing the magnetic field ($\omega_M = 0$), the dispersion of such waves is represented by dashed curves. Above the half-space (at high thickness), these waves are absent. In the presence of a magnetic field, the dispersion of the magnetoplasmon changes mainly in the region $\omega_0$, and with increasing thickness at low frequencies, it better corresponds to the dispersion of the H-polariton. Depending on the thickness, H-polariton waves can be either forward or backward, although the dispersion at low frequencies is negative. For a magnetoplasmon, the wave is forward, except for the branch with extremely low deceleration, where it is backward.

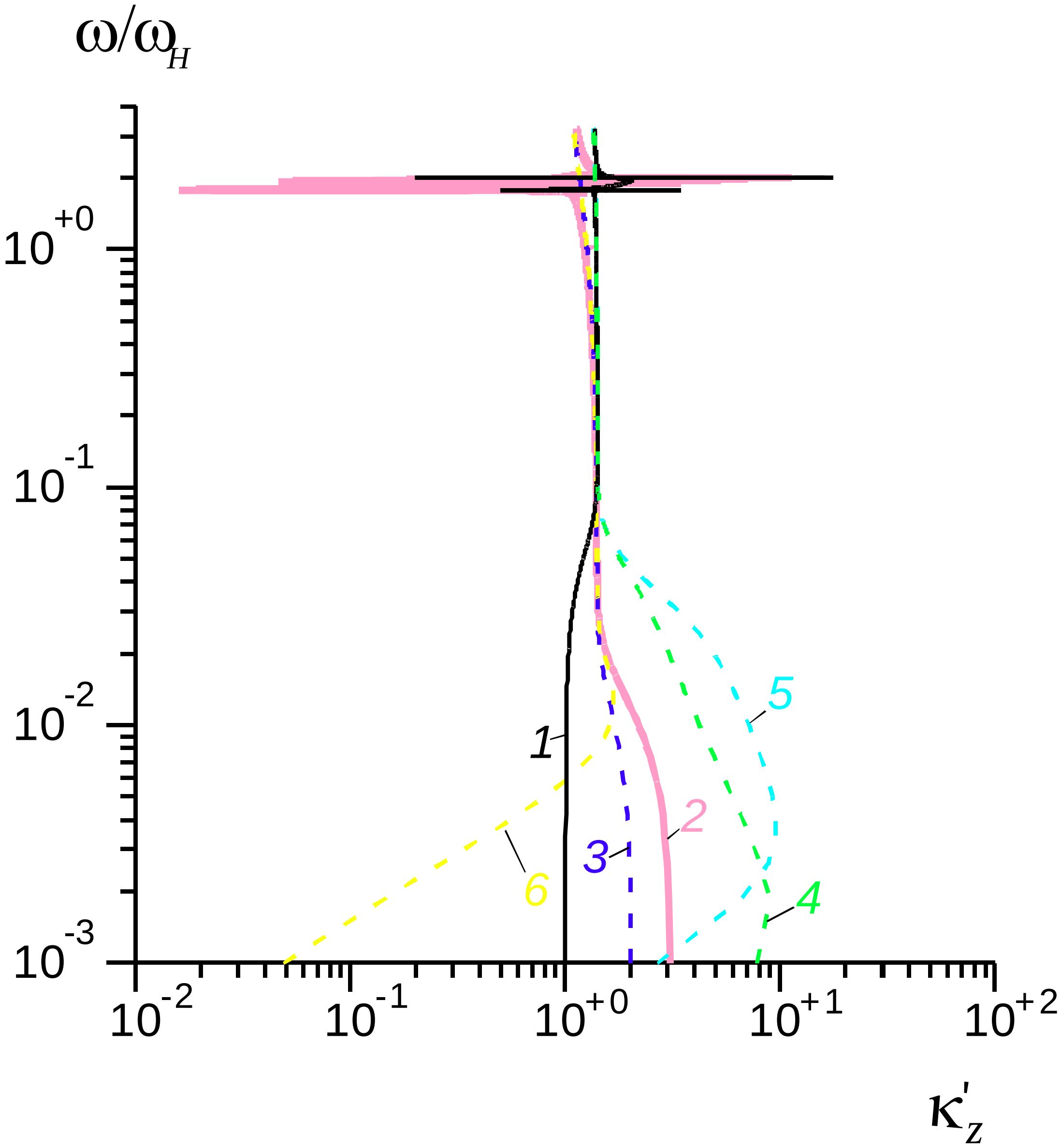

Fig. 6. The deceleration dispersion $\kappa'_z$ for DE (3) in the presence of a magnetic field (curves 1, 2) and for a plate undisturbed by the field at different thicknesses *t* (mm): 1 (curves 1, 3, 5); 0.1 (2, 4, 6). DP $\varepsilon$=14-0.0001i (curves 1-4), $\varepsilon$=3-0.0001*i* (5, 6)

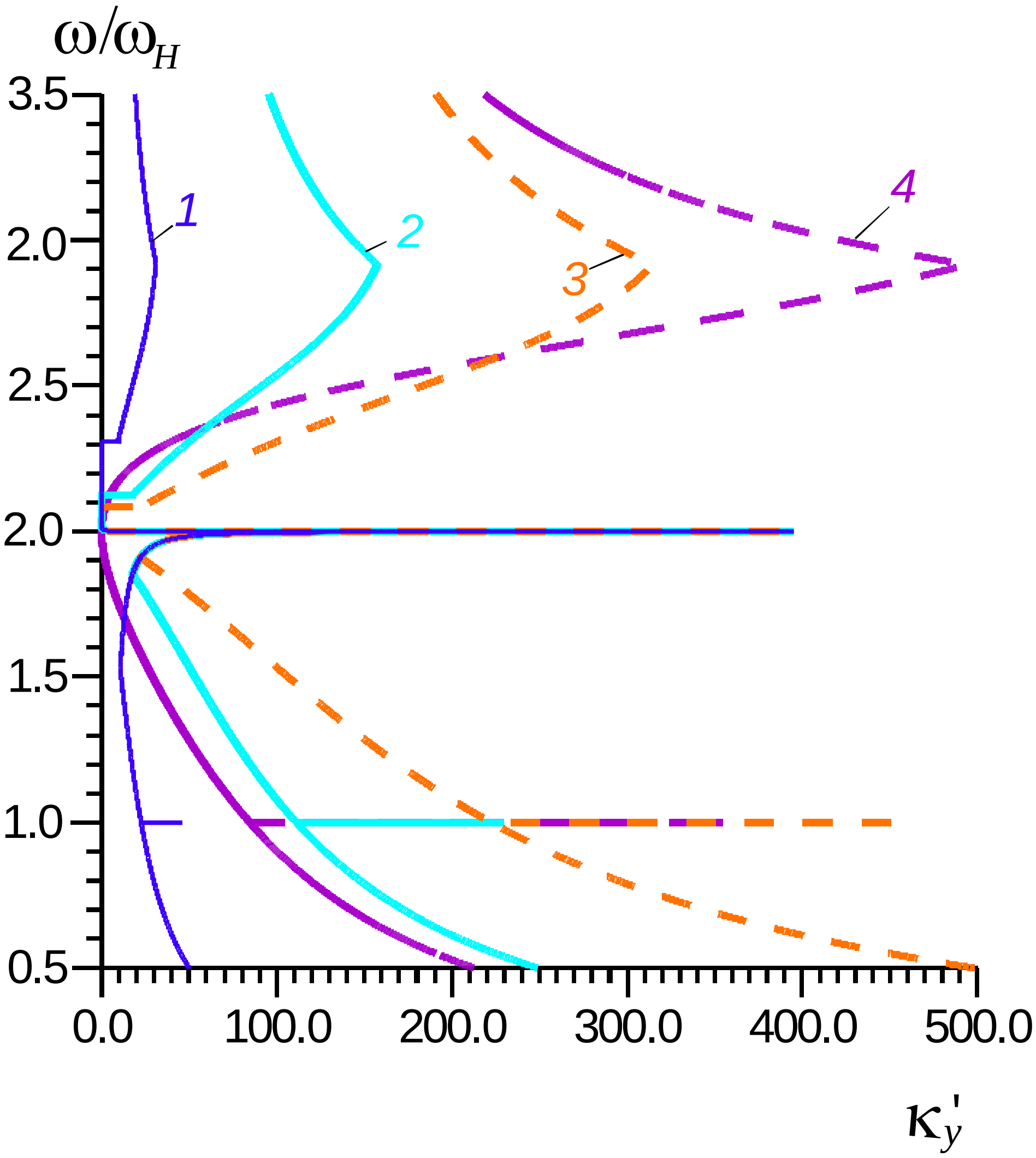

Fig. 7. Deceleration $\kappa_y'$ dispersion according to (10) for different thicknesses $t$ (mm): 1 (curve 1), 0.5 (2), 0.1 (3,4). Curves (1-3) are constructed according to (10). Curve 4 corresponds to MSA

Figure 7 shows an iterative solution of DE (10) at different thicknesses. The dashed curve shows the MSA result corresponding to curve 3. The sign of the dispersion of all curves 1-4 defines forward and backward waves. In Fig. 7, the waves are backward in the range $0.5 < \omega / \omega_H < 1$. Near the frequency $\omega_H$, deceleration and losses increase, and the wave is changing from backward to forward. When $1.581 < \omega / \omega_H < 1.91$, the forward wave is changed to backward, and then becomes forward again. In the frequency range $2\omega_H$, the deceleration and losses increase, the wave changes the status from a forward to a backward one, becomes fast and then a forward again. In the area of $\omega_1$ the exact branch 3 intersects with the MSA 4, and in the area $\omega > \omega_1$ the waves both for the exact DE and for the MSA are forward, despite the fact that negative dispersion appears. The smaller the thickness $t$, the grater deceleration in the area of surface MSW. Note that the MSA formula is explicit and does not require iterations. The iterations for Figures 6 and 7 converged with a relative accuracy of $10^{-8}$. The direct iteration method was used. Its peculiarity is that it converges to one of the existing branches, or diverges. To converge to a particular branch, choose a close initial approximation and use a formula that satisfies the principle of contracting maps. To do this, you need to transform the DE, which is fashionable to do in an infinite number of ways. To clarify the question of the presence of other roots, the real roots of the real part of DE (3) were calculated. It should be noted that the exclusion of dissipation leads to the appearance of poles, and dissipation affects the position of such roots. A modification of the direct iteration method and the minimal residual method to improve convergence is considered in [34].

Figure 8-10 shows the results of the MC simulation.

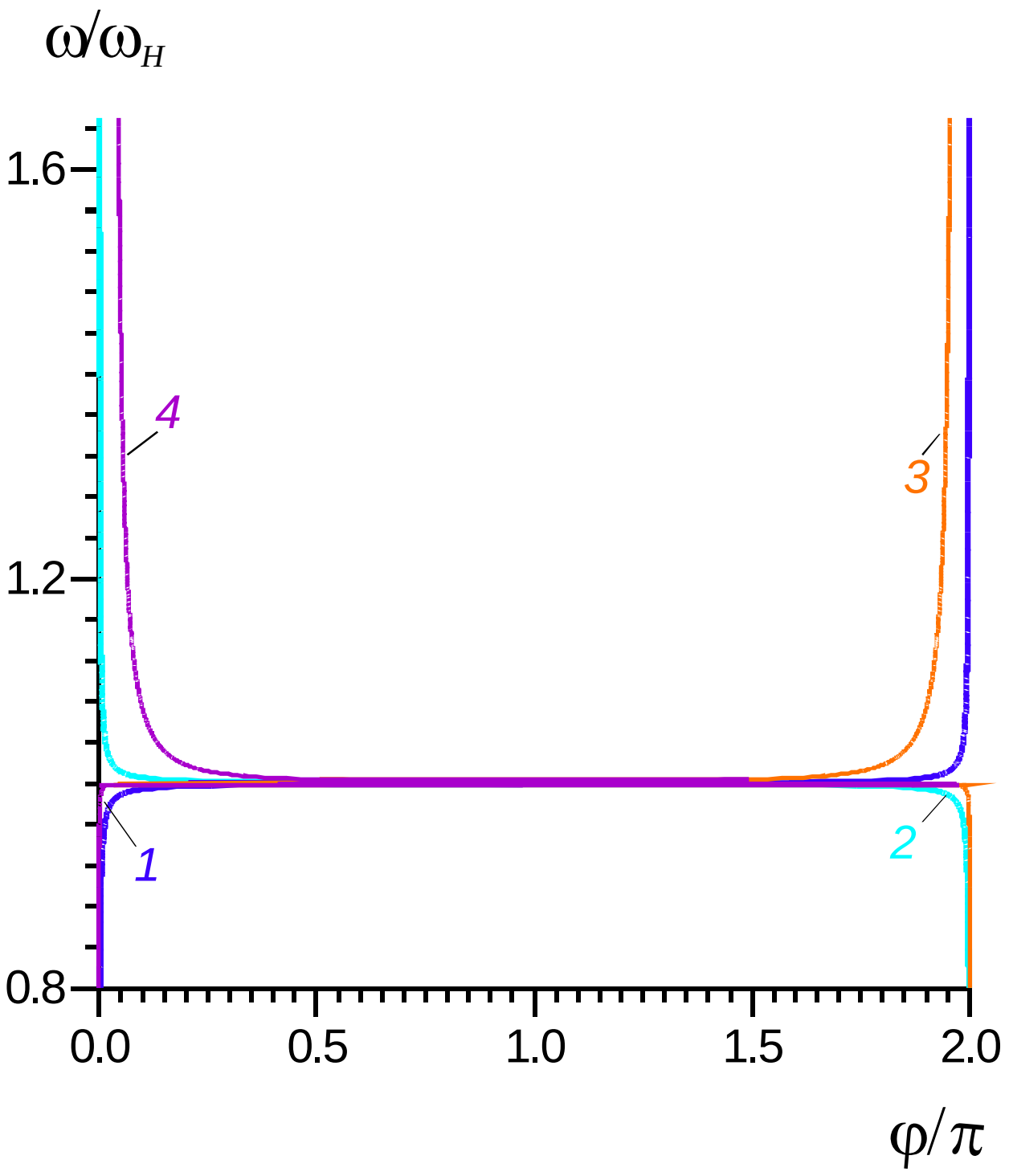

Fig. 8. Four branches of the BZ (1, 2, 3, 4) for $t=t_d=0.5$ mm

Branch 1 of Fig. 1 runs from left to right, almost up to the frequency $\omega_H$, in the region $\omega_H$ it bends and runs almost parallel to the axis, then bends and goes up. Branch 2 of Fig. 1 goes the same way, but from left to right. In the center of the zone, these regions correspond to an almost zero group velocity and a highly variable phase velocity. Branch 3 goes from right to left, bends into a “beak” and goes up from left to right. Branch 4 goes the other way around: from left to right, bends into a “beak" and goes up from right to left.

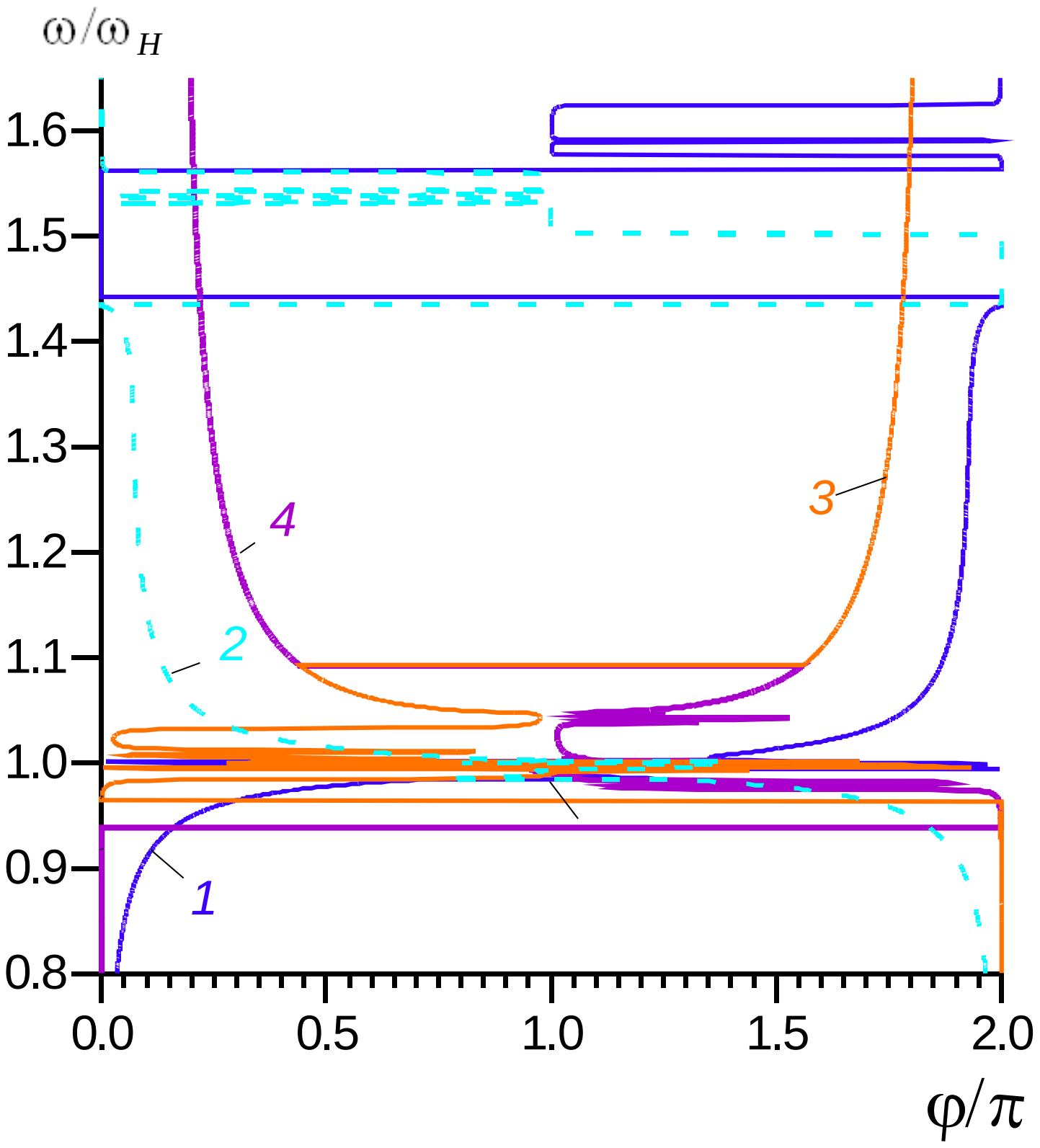

Fig. 9. Four BZ branches (1, 2, 3, 4) for $t=td=2.0$ mm

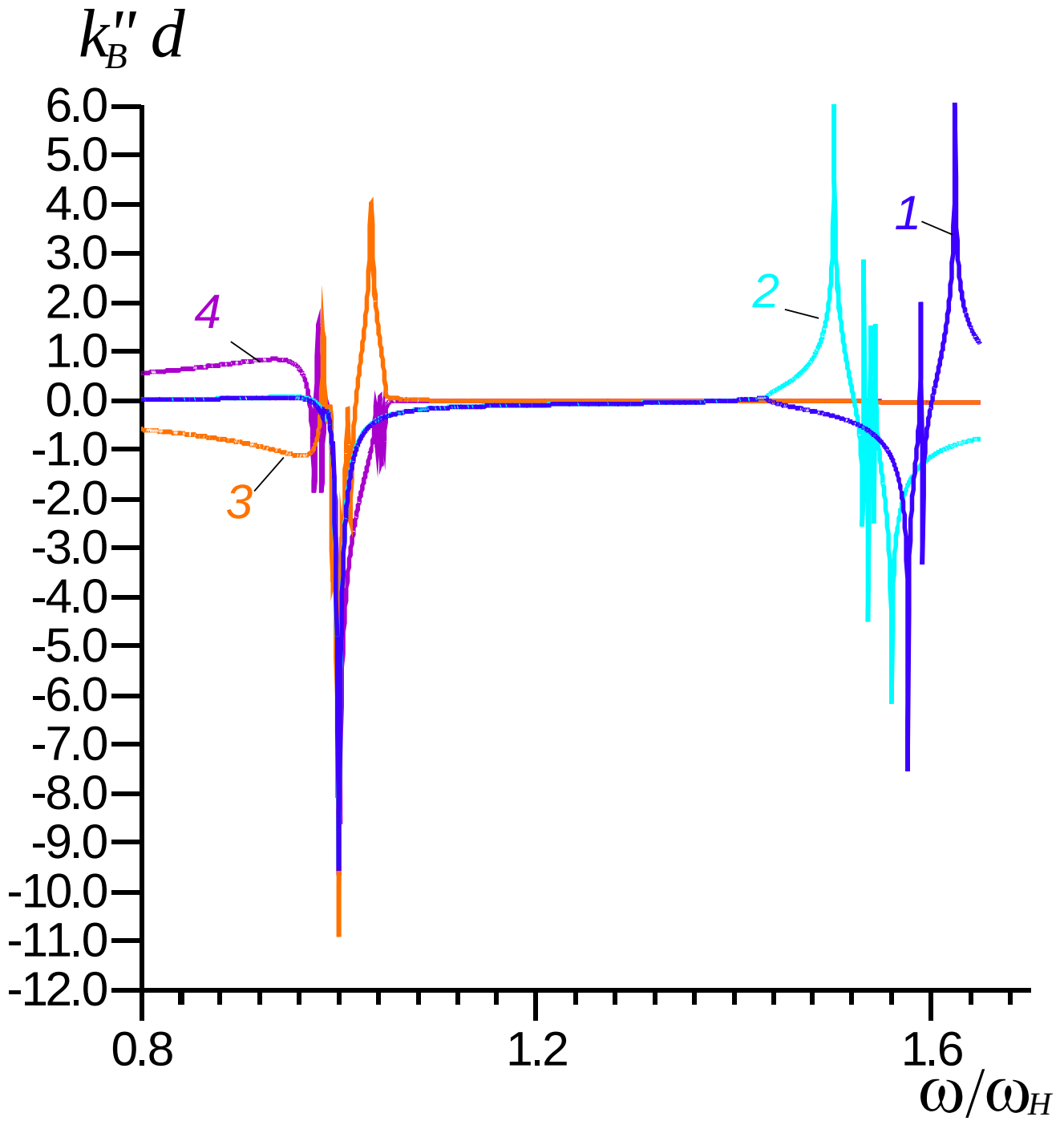

Fig. 10. Normalized losses $k''_B d = -\operatorname{Im}(\varphi)$ for four branches fig. 9

With significant losses, the “beaks" do not reach the $\varphi=\pi$ area. As losses decrease, they stretch out and represent almost horizontal lines reaching the boundaries of the zone. In the area of the “beak”, the frequency derivative with respect to the angle is infinite, which corresponds to the transition of the group velocity through infinity. A change in the loss sign in Fig. 10 means a transition from forward waves to reverse waves, and vice versa.

Saturation magnetization $\mu_0 M_0$=1750 Gs or 0.175 Tl is used in all calculations. Since $\gamma_e = 1.760852 \times 10^{11}$ GHz/T, we have a circular frequency $\omega_M$=30.815 GHz. For the magnetic field tangent to the layer, the internal field coincides with the external field, which was assumed to be $H_0$=4613.4 A/m (approximately 583 Oe), which provides the ratio $\omega_M / \omega_H = 3$. In the case of normal magnetization, it is also taken $\omega_M / \omega_H = 3$, taking into account the demagnetization factor $H_0$=187006 A/m and the circular frequency $\omega_H$=10.565 GHz. The attenuation parameter was taken to be $\alpha$=0.001, the relaxation frequency $\omega_r$=0.01 GHz, DP $\tilde{\varepsilon} = \varepsilon = 14$. For a field normal to the layers, the internal magnetic field, taking into account the demagnetizing factor, is equal to $H_{in}$ =47745.5 A/m. Writing the wave along the $z$ axis as $\exp\left(-ik'_B z - k''_B z\right)$, we see that the wave is forward, if $k'_B$ and $k''_B$ of the same sign, i.e. the losses $k''_B$ are positive. Then the phase and the energy move in the same direction. If the losses are negative, the energy moves in the direction of increasing losses opposite to the phase, and the wave is backward. Expressing the frequency from the Fresnel equation $\omega = \Omega\left(\mathbf{k}\right)$ in the form of isofrequency surfaces for dissipative MC, we have that the gradient $\nabla_{\mathbf{k}'} \Omega\left(\mathbf{k}' - i\mathbf{k}''\right)$ does not determine the direction of energy movement [32]. To do this, it is necessary to determine the Poynting vector and its projections on the normal to the surface of the isofrequencies. The Fresnel equation itself splits into two parts: for the real and imaginary parts [32], while the phase moves along $\mathrm{Re}(\mathbf{k})$, and the attenuation is directed along $\mathbf{k}''$.

Thus, the transfer matrix method is quite universal for plane-layered structures. The paper considers the simplest tasks for a single layer. They can be easily generalized to an arbitrary number of layers. In areas of very high decelerations, the electrodynamic description provides a good match with the MSA. However, it contains other modes (see, for example, [9]). In the region of extremely large decelerations, losses are also very high (on the order of decelerations) and decrease sharply with decreasing deceleration. There are no losses for modes traveling at the speed of light. In areas where the MSA is valid and the losses are small, forward and reverse waves are determined by the dispersion: the negative anomalous dispersion corresponds to the backward wave. In areas where losses are significant, forward and backward waves are determined by the sign of magnitude $k'k''$: the backward waves correspond to a negative value. In this case, the reverse wave may correspond to the normal positive dispersion and vice versa. Losses limit the maximum deceleration, while a “beak” is formed in the area of its maximum, where the group velocity passes through infinity with a change of sign. This should not be misleading, since in dissipative structures, the group velocity does not characterize the propagation of energy. It is determined by the Poynting vector. Also, a negative dispersion does not mean a backward wave [26]. The search for complex roots and, accordingly, dispersion branches with significant dissipation is a very difficult and ambiguous task, given their large number. It can be solved as follows. We assume that dissipation is absent and find all the real and imaginary roots. We gradually increase the dissipation and search for the roots using the iteration method. Unfortunately, iterative methods with an arbitrary initial value do not always converge to the desired root, but often simply diverge. The initial approximation should be close enough to the root. If the desired root is found at the frequency $\omega$, then it can be taken as an initial approximation for the frequency $\omega + \Delta\omega$. Using small steps $\Delta\omega$, it is possible to build a dispersion branch. The same applies to losses. Small step-by-step increases in the dissipation parameter over several iterations make it possible to obtain the exact root for a given frequency. In the field of large slowdowns, an MSA solution can be used as an initial approximation.

**Financing the work**

The work was carried out with the financial support of the Ministry of Education and Science of the Russian Federation within the framework of the state assignment (FSRR-2026-0006).

**Conflict of interest**

The author declares that he has no conflict of interest.

## APPLICATION

Maxwell's equations for the YIG layer are written as:

$$\partial_x E_y / k_0 = -i\left(1 - \frac{\kappa_y^2}{\varepsilon}\right) h_z - \frac{i\kappa_y \kappa_z}{\varepsilon} h_y ,$$

$$\partial_x h_z / k_0 = -i\varepsilon\left(1 - \frac{\kappa_z^2}{\varepsilon\mu}\right) E_y - \frac{i\kappa_z \kappa_y}{\mu} E_z + \frac{\kappa_z \beta}{\mu} h_y ,$$

$$\partial_x E_z / k_0 = \frac{\kappa_z \beta}{\mu} E_y - \frac{i\kappa_z \kappa_y}{\varepsilon} h_z - \frac{\beta \kappa_y}{\mu} E_z + i\mu\left(1 + \frac{\kappa_z^2}{\mu\varepsilon} - \frac{\beta^2}{\mu^2}\right) h_y ,$$

$$\partial_x h_y / k_0 = \frac{i\kappa_y \kappa_z}{\mu} E_y + i\varepsilon\left(1 - \frac{\kappa_y^2}{\varepsilon\mu}\right) E_z + \frac{\kappa_y \beta}{\mu} h_y , \tag{A1}$$

$$E_x = \frac{\kappa_z h_y - \kappa_y h_z}{\varepsilon} ,$$

$$h_x = \frac{\kappa_y E_z - \kappa_z E_y}{\mu} + \frac{i\beta h_y}{\mu}.$$

In momentum space, the operator $\nabla\times\nabla\times$ is defined by the matrix

$$\nabla\times\nabla\times = \begin{bmatrix} k_y^2 + k_z^2 & -k_x k_y & -k_x k_z \\ -k_y k_x & k_x^2 + k_z^2 & -k_y k_z \\ -k_z k_x & -k_z k_y & k_x^2 + k_y^2 \end{bmatrix}. \tag{A2}$$

We have a representation of the components of the fields outside the YIG film:

$$\begin{gathered}
E_y = E_{0y} \exp\left(-ik_y - ik_z z + ik_x x\right), \\
h_z = -E_{0y} \rho_e^{-1} \exp\left(-ik_y - ik_z z + ik_x x\right), \\
E_z = E_{0z} \exp\left(-ik_y - ik_z z + ik_x x\right), \\
h_y = E_{0z} \rho_h^{-1} \exp\left(-ik_y - ik_z z + ik_x x\right).
\end{gathered} \tag{A3}$$

$$\begin{gathered}
E_y = E_{ty} \exp\left(-ik_y - ik_z z - ik_x \left(x - t\right)\right), \\
h_z = E_{ty} \rho_e^{-1} \exp\left(-ik_y - ik_z z - ik_x \left(x - t\right)\right), \\
E_z = E_{tz} \exp\left(-ik_y - ik_z z - ik_x \left(x - t\right)\right), \\
h_y = -E_{tz} \rho_h^{-1} \exp\left(-ik_y - ik_z z - ik_x \left(x - t\right)\right).
\end{gathered} \tag{A4}$$

From the first two equations (2.4) we find

$$E_{ty} = \begin{vmatrix} E_{0y} & \left(T_{13}^{\mu} - T_{14}^{\mu} \rho_h^{-1}\right) \\ -E_{0y} \rho_e^{-1} & \left(T_{23}^{\mu} - T_{24}^{\mu} \rho_h^{-1}\right) \end{vmatrix} / \Delta, \tag{A5}$$

$$E_{tz} = \begin{vmatrix} \left(T_{11}^{\mu} + T_{12}^{\mu} \rho_e^{-1}\right) & E_{0y} \\ \left(T_{21}^{\mu} + T_{22}^{\mu} E_{ty} \rho_e^{-1}\right) & -E_{0y} \rho_e^{-1} \end{vmatrix} / \Delta, \tag{A6}$$

where $\Delta$ is the determinant of the matrix. We substitute them into the other two:

$$E_{0z} \Delta = \left(T_{31}^{\mu} + T_{32}^{\mu} \rho_e^{-1}\right) a\left(k_y, k_z\right) E_{0y} - \left(T_{33}^{\mu} - T_{34}^{\mu} \rho_h^{-1}\right) b\left(k_y, k_z\right) E_{0y}, \tag{A7}$$

$$E_{0z} \rho_h^{-1} \Delta = \left(T_{41}^{\mu} + T_{42}^{\mu} \rho_e^{-1}\right) a\left(k_y, k_z\right) E_{0y} - \left(T_{43}^{\mu} - T_{44}^{\mu} \rho_h^{-1}\right) b\left(k_y, k_z\right) E_{0y}. \tag{A8}$$

Now we divide the first equation by the second and get DE (2.5)

$$\det \begin{bmatrix} \kappa_y^2 + \kappa_z^2 - \varepsilon\mu & -\kappa_x \kappa_y + i\varepsilon\beta & -\kappa_x \kappa_z \\ -\kappa_y \kappa_x - i\varepsilon\beta & \kappa_x^2 + \kappa_z^2 - \varepsilon\mu & -\kappa_y \kappa_z \\ -\kappa_z \kappa_x & -\kappa_z \kappa_y & \kappa_x^2 + \kappa_y^2 - \varepsilon \end{bmatrix} = 0, \tag{A9}$$

$$B = 2\varepsilon\mu - \left(\mu + 1\right)\left(\kappa_x^2 + \kappa_y^2\right), \tag{A10}$$

$$C = \left[\mu\left(\kappa_x^2 + \kappa_y^2\right) - \varepsilon\mu_\tau^2\right]\left(\kappa_x^2 + \kappa_y^2 - \varepsilon\right). \tag{A11}$$

$$\hat{T}_x(\theta) = \begin{bmatrix} 1 & 0 & 0 \\ 0 & \cos(\theta) & \sin(\theta) \\ 0 & -\sin(\theta) & \cos(\theta) \end{bmatrix}. \tag{A12}$$

$$\overleftrightarrow{A}^{\mu x} = \begin{bmatrix} \dfrac{-i\mu_{xz}\kappa_z}{\mu} & \dfrac{-i\left(\mu_{xz}^2 + \mu\mu_{zz}\right)}{\mu} & 0 & \dfrac{i\left(\mu_{zx}\mu_{xy} - \mu\mu_{zy}\right)}{\mu} \\ -\dfrac{i\left(\varepsilon\mu + \kappa_z^2\right)}{\mu} & -\dfrac{i\kappa_z\mu_{xz}}{\mu} & 0 & -\dfrac{i\kappa_z\mu_{xy}}{\mu} \\ -\dfrac{i\mu_{yx}\kappa_z}{\mu} & \dfrac{\mu\mu_{yz} - i\mu_{yx}\mu_{xz}}{\mu} & 0 & \dfrac{\mu^2 - i\left(\kappa_z^2\mu - \varepsilon\mu_{xy}^2\right)}{\varepsilon\mu} \\ 0 & 0 & i\varepsilon & 0 \end{bmatrix}, \tag{A13}$$

$$\begin{vmatrix} \kappa_z^2 - \varepsilon\mu & -\varepsilon\mu_{xy} & -\kappa_x\kappa_z - \varepsilon\mu_{xz} \\ -\varepsilon\mu_{yx} & \kappa_x^2 + \kappa_z^2 - \varepsilon\mu_{yy} & -\varepsilon\mu_{yz} \\ -\kappa_x\kappa_z - \varepsilon\mu_{zx} & -\varepsilon\mu_{zy} & \kappa_x^2 - \varepsilon\mu_{zz} \end{vmatrix} = 0. \tag{A14}$$

The components of the fields are expressed in terms of the longitudinal components $E_x$ and $h_x$:

$$E_y = \rho_{ex}\alpha_{zx}E_x + \left(\beta_{zx}^{\pm} - \rho_{ez}^{\pm}\right)h_x,$$

$$E_z = \rho_{ex}\alpha_{yx}E_x + \rho_{ex}\beta_{yx}h_x,$$

$$h_y = \alpha_{yx}^{\pm}E_x + \beta_{yx}h_x,$$

$$h_z = \alpha_{zx}E_x + \beta_{zx}^{\pm}h_x, \tag{A15}$$

$$\alpha_{zx} = \frac{i\beta k_0^3\varepsilon^2}{\left(k_0^2\varepsilon\mu + k_x^2\right)k_x},$$

$$\beta_{zx}^{\pm} = \frac{-\beta^2 k_0^4\varepsilon^2\mu_\tau^2 + k_0^2\varepsilon\mu\left(k_x^2 - k_z^2\right) + k_x^2k_z^2}{\left(k_0^2\varepsilon\mu + k_x^2\right)k_xk_z},$$

$$\alpha_{yx}^{\pm} = \frac{k_0\varepsilon k_z}{k_0^2\varepsilon\mu + k_x^2},$$

$$\beta_{yx} = \frac{-i\beta k_0^2\varepsilon}{k_0^2\varepsilon\mu + k_x^2},$$

where are the wave resistances indicated: $\rho_{ex} = k_x/(k_0\varepsilon)$, $\rho_{ez}^{\pm} = k_z/(k_0\varepsilon)$.

The wave resistances of *E*-waves $\rho_e = E_x/h_y = k_z/(k_0\varepsilon)$ and *H*-waves $\rho_h = -E_y/h_x = k_0/k_z$ are included in the transmission matrices

$$\hat{T}_{e,h}(t_d) = \begin{bmatrix} \cos(k_zt_d) & \pm i\rho_{e,h}\sin(k_zt_d) \\ \pm i\rho_{e,h}^{-1}\sin(k_zt_d) & \cos(k_zt_d) \end{bmatrix}. \tag{A16}$$

In them, the upper sign corresponds to the matrix $\hat{T}_e(t_d)$, and the lower sign corresponds to the matrix $\hat{T}_h(t_d)$, since the first connects the components $E_x$ and $h_y$, and the second connects the components $E_y$ and $h_x$, $k_z = \sqrt{k_0^2 - k_x^2}$. The complete layer transfer matrix has a block-diagonal form

$$\overleftrightarrow{T}_{\varepsilon}(t_d) = \begin{bmatrix} \hat{T}_e(t_d) & \hat{\mathbf{0}} \\ \hat{\mathbf{0}} & \hat{T}_h(t_d) \end{bmatrix}. \tag{A17}$$

The rotation matrix relative to the $y$ axis by an angle of $\theta$ has the form

$$\hat{T}_y(\theta) = \begin{bmatrix} 0 & \cos(\theta) & \sin(\theta) \\ 1 & 0 & 0 \\ 0 & -\sin(\theta) & \cos(\theta) \end{bmatrix}. \tag{A18}$$

$$\overleftrightarrow{T}^{\mu z}(t) = \exp\left(\overleftrightarrow{A}^{\mu z} k_0 t\right) = \sum_{k=1}^{4} \exp(\lambda_k k_0 t) \frac{\prod\limits_{\substack{j=1 \\ j \neq k}}^{4} \left(\overleftrightarrow{A}^{\mu z} - \lambda_j \hat{I}\right)}{\prod\limits_{\substack{j=1 \\ j \neq k}}^{4} \left(\lambda_k - \lambda_j \hat{I}\right)}. \tag{A19}$$

Decomposition (N19) also applies to the matrix $\overleftrightarrow{T}^{\mu x}(t)$.